\documentclass[twocolumn,aps,pre,superscriptaddress,showkeys]{revtex4-1}
\usepackage{graphicx,color,colortbl}
\usepackage{epstopdf}
\usepackage{bm}
\usepackage{eucal}% altera il mathcal
\usepackage{mathrsfs}% per i caratteri col \mathscr

\usepackage[dvipsnames]{xcolor}
\usepackage{hyperref}
\definecolor{hypcolor}{named}{BlueViolet}
\hypersetup{colorlinks=true, citecolor=hypcolor, urlcolor=hypcolor, linkcolor=hypcolor}

\usepackage{amsmath}
\usepackage{amsthm}
\usepackage{epsfig}
 
\newcommand{\be}{\begin{equation}} 
\newcommand{\ee}{\end{equation}}
\newcommand{\bea}{\begin{eqnarray}} 
\newcommand{\eea}{\end{eqnarray}}
\newcommand{\bes}{\begin{subequations}} 
\newcommand{\ees}{\end{subequations}}

\begin{document}
\title{The $\pi$-transition: \\ A Tipping Point for the Kuramoto Model with Repulsive Triadic Interaction}
	\author{Nicolas Peteri}
	\affiliation{Laboratoire de Physique Théorique et Modélisation, UMR 8089, CY Cergy Paris Université, CNRS, 2 avenue Adolphe Chauvin, 95302 Cergy-Pontoise, France}
	\author{Simona Olmi}
    \email[corresponding author: ]{simona.olmi@cnr.it}
	\affiliation{CNR, Consiglio Nazionale delle Ricerche, Istituto dei Sistemi Complessi, via Madonna del Piano 10, 50019, Sesto Fiorentino, Italy}
	\affiliation{INFN, Sezione di Firenze, Via Sansone 1, 50019 Sesto Fiorentino, Italy}
	\author{Alessandro Torcini}
		\affiliation{Laboratoire de Physique Théorique et Modélisation, UMR 8089, CY Cergy Paris Université, CNRS, 2 avenue Adolphe Chauvin, 95302 Cergy-Pontoise, France} 	 
		\affiliation{CNR, Consiglio Nazionale delle Ricerche, Istituto dei Sistemi Complessi, via Madonna del Piano 10, 50019, Sesto Fiorentino, Italy}
\affiliation{INFN, Sezione di Firenze, Via Sansone 1, 50019 Sesto Fiorentino, Italy}   
	
	\date{\today}

\begin{abstract}
We have characterized in detail the synchronization (de-synchronization) transitions and the different regimes emerging in a
fully coupled network of $N$ Kuramoto phase oscillators with an extra repulsive triadic interaction,
for Gaussian distributed natural frequencies $\{\omega_i\}$.
Our analysis is based on accurate numerical simulations joined to self-consistent mean field analysis.
The triadic interactions promote the emergence of a symmetric two cluster state from the asynchronous regime,
where each cluster is highly synchronized and composed of $N/2$ oscillators with equally
distributed positive and negative natural frequencies. For sufficiently large pair-wise coupling $\lambda$,
partially synchronized initial states give rise to two equally populated clusters, where the percentage 
$p^+$ ($p^-$) of oscillators with positive (negative) frequencies $\omega_i$
in each cluster is determined by the initial level $\eta$ of synchronization among the oscillators. 
The two clusters form at an angular distance $\Delta \Phi$, which increases by decreasing $\lambda$,
until a catastrophic event occurs below some critical $\lambda^{(\pi)}$ value:
the $\pi$-transition, where the two clusters go in anti-phase ($\Delta \Phi=\pi$).
This determines an abrupt vanishing of the Kuramoto order parameter $R$ and the
consequent destabilization of the two cluster state configuration. However, the two cluster state is
almost immediately reformed in a different symmetric configuration,
characterized by a percentage $1-p^+$ ($1-p^-$) of oscillators with positive 
(negative) natural frequencies present in each cluster, at an angle $\Delta \Phi < \pi$. The $\pi$-transition can be considered
a tipping point, since it is not possible to come back to the previous consiguration simply increasing $\lambda$,
once the system collapses into the new two cluster configuration; indeed the two configurations coexist for $\lambda \ge \lambda^{(\pi)}$.
Finally we demonstrate the generality of the $\pi$-transition, showing that it can be also observed in adaptive
Kuramoto oscillators in the fast adaptation limit and in the higher-order Kuramoto model with inertia
for small values of the mass.
\end{abstract}

\maketitle

\section{Introduction}
 
The Kuramoto model has been introduced more than half a century ago \cite{kuramoto1975}
as a simple model to describe the emergence of sysnchronization in 
a population of heterogenous phase oscillators. Since then, this mathematical solvable model
and its modifications have found applications in many research contexts \cite{kuramoto2026},
ranging from neural dynamics \cite{breakspear2010} to social interactions  \cite{heggli2019}, 
from power grid analysis  \cite{filatrella2008}  to machine learning \cite{miyato2025}.

The Kuramoto model still represents a very active field of research and,
in particular, its generalization to many body interactions is gaining
more and more interest in the last years \cite{Battiston2020,boccaletti2023}.

Many body terms, as well as higher harmonics, 
emerge naturally whenever one considers the reduction of the mean field complex Ginzburg-Landau
equation to a model of $N$ coupled phase oscillators beyond the first order approximation
\cite{leon2019}. In particular, at the lowest orders, a bi-harmonic pair-wise coupling term as well as
triadic interactions terms emerge naturally besides the usual
Kuramoto-Sakaguchi model. As shown in \cite{leon2019}, the triadic terms can be
either symmetric or asymmetric with respect to the reference
oscillator. In the symmetric case, the triadic interaction can be rewritten
as a bi-harmonic term in the reference phase proportional
to the square of the modulus of the Kuramoto order parameter $R$.
Instead, in the asymmetric case, the amplitude of the term is
proportional to the product between $R$ and the modulus of the second Kuramoto-Daido order parameter \cite{daido1996},
while the reference phase appears in a simple harmonic term.
Analogous terms emerge by considering the phase reduction of $N$ weakly coupled dynamical systems close to a
supercritical Hopf bifurcation for sufficiently small coupling terms \cite{ashwin2016}.

The Kuramoto model with pair-wise and three body symmetric interactions 
has been recently examined in \cite{carballosa2023}, revealing that the higher
order interactions promote the emergence of a phase of coexisting two cluster states 
(see also \cite{ashwin2016}). In particular, the analysis in \cite{carballosa2023}
has shown that, for repulsive triadic interactions, the two cluster state
looses stability via an abrupt transition, termed $\pi$-transition. The full
characterization of this transition and the investigation of its origin
will be the main subject of this paper. 

The paper is organised as follows. In Section II are introduced the model
and the simulation protocols employed in our analysis. Section III is devoted 
to the mean-field analysis based on self-consistent approaches and to the presentation of
simple approximations obtained for the Kuramoto order parameter in the two cluster states.
The results of the characterization of the synchronization and de-synchronization transitions
connecting asynchronous and two cluster states are reported in Section IV with particular enphasis on the
$\pi$-transition. The sub-section \ref{scaling} analyzes possible scaling laws for the critical
couplings and the order parameter emerging for different values of the standard deviation of the Gaussian
distribution of the natural frequencies and for different triadic coupling strengths.
The detailed derivation of the critical coupling $\lambda^{(\pi)}$ is contained in the Appendix \ref{appA}.
The influence of noise on the studied transitions and their robustness is examined in
sub-section \ref{noise}. The generalization of the $\pi$-transition and of the associated
phase-diagrams is analyzed for different percentages of initially phase-locked oscillators 
in sub-section \ref{generalizations}. Section V concerns adaptive Kuramoto models that can
display as well the $\pi$-transition. Finally, a synthetic discussion of the results is reported
in Section V with an outlook on possible future developments of this research line.

\section{Methods}

\subsection{The Model}

In this paper we consider an extension of the classical Kuramoto model \cite{Kuramoto2012},
encompassing a triadic symmetric interaction term, for an ensemble of $N$ globally coupled oscillators.
The evolution equation for a generic phase oscillator $\theta_i \in [-\pi:+\pi]$ is the following:

\begin{eqnarray}
& &\frac{d\theta_i(t)}{dt} = \omega_i+\frac{\lambda}{N}\sum^N_j\sin{(\theta_j-\theta_i)}  \nonumber \\
  &+& \frac{\mu}{2N^2}\sum^N_{j,k =1}\sin{(\theta_j+\theta_k-2\theta_i)} \quad i=1,\dots, N
   \quad ;
    \label{eq:2}
\end{eqnarray}
where $\lambda$ ($\mu$) is the pair-wise (triadic) interaction strength. In this paper we will
limit to consider repulsive triadic interactions : i.e., $\mu < 0$.

The model can be rewritten in terms of the complex mean-field variable \cite{Kuramoto2012}
\begin{equation}
  Z =  R {\rm e}^{j \Psi} = \frac{1}{N} \sum_{i=1}^N {\rm e}^{j \theta_i}  \quad .
    \label{R}
\end{equation}
whose modulus $R$ is usually employed to measure the level of synchronization among 
phase oscillators: namely, $R \propto 1/\sqrt{N}$ for an asynchronous state (AS), while 
$R$ assumes finite values for a partially synchronized (PS) state and $R=1$
in a fully synchronized (FS) regime.

The evolution equation \eqref{eq:2} takes the following form  in terms of the mean-field variable \eqref{R}
\begin{eqnarray}
\frac{d\theta_i(t)}{dt} &=& \omega_i+
     \lambda R \sin(\Psi - \theta_i) \nonumber \\
    &+& \frac{\mu}{2} R^2 \sin(2(\Psi-\theta_i))    \quad i=1,\dots,N \quad ;  
    \label{eq:mf2}
\end{eqnarray} 
where, due to the triadic symmetric interaction, a quadratic term $R^2$ is now present, 
as well as a bi-harmonic term \cite{Tanaka2011,komarov2015}.
 
The natural frequencies $\{\omega_i\}$ are assumed to be distributed as a unimodal Gaussian,
$$g(\omega) =\frac{1}{\sqrt{2\pi} \Delta}e^{\frac{-\omega^2}{2\Delta^2}}$$ 
where $\Delta$ is the standard deviation and the probability distribution function (PDF) is centered in zero. Moreover,
the associated cumulative distribution function (CDF) is
\begin{equation}
\Phi\left(\frac{\omega}{\Delta}\right)=\frac{1}{2}\left[1+{\rm erf}\left( \frac{\omega}{\sqrt{2} \Delta}\right)\right] \quad .
\end{equation}

The simulations have been performed by employing Gaussian natural frequencies generated either
randomly or deterministically by solving the following equation self-consistently:
\begin{equation}
2 \Phi\left(\frac{\omega_i}{\Delta}\right) -1 =
{\rm erf}\left( \frac{\omega_i}{\sqrt{2} \Delta}\right) = \frac{2i-1}{N}-1
\quad  ;
\end{equation}
which amounts to select $N$ frequencies $\omega_i$ corresponding to equispaced values of the CDF: 
i.e, $\Phi\left(\frac{\omega_i}{\Delta}\right)=(\frac{i}{N}-\frac{1}{2N})$ with $i=1,\dots, N$.

\subsection{Simulation Protocols and Initial Configurations}
\label{simprot}
 
Hereby we consider two main protocols to examine both the synchronization and de-synchronization transitions. The first protocol, termed {\it forward adiabatic} (FA), is employed to characterize the synchronization transition. In this case, we start from an asynchronous state (AS) with uniformly distributed phases in the interval $[-\pi:+\pi]$, and we quasi-adiabatically increase the parameter $\lambda$ by maintaining $\mu$ constant. Instead, to explore the de-synchronization transition we employ the so-called {\it backward adiabatic} (BA) protocol. This protocol amounts to start, for some large values of $\lambda$, with all oscillators belonging to a single cluster, which corresponds to a fully synchronized (FS) regime where $\theta_i (0) \equiv \theta_0$ for all $i=1,\dots,N$, and then to quasi-adiabatically decrease $\lambda$ with fixed $\mu$.

We also examine variations of the BA protocol by initializing the oscillators such that they form a two cluster state symmetrically
populated (i.e. where each cluster is composed by $N/2$ oscillators).
Specifically, oscillators are either initialized with a positive initial phase $+\theta_0$ or with a negative one $-\theta_0$ and the
variations of the BA protocol are represented by the different percentage $p^+=(1+\eta)/2$ ($p^-=(1-\eta)/2$) of oscillators with positive (negative) natural frequencies that are initially located in the cluster at $+\theta_0$, where $-1 \le \eta \le 1$.
Due to the symmetry of the natural frequency distribution, the percentage of oscillators with positive (negative) natural frequencies in the negative phase cluster will be given by $1-p^+=(1-\eta)/2$ ($1-p^-=(1+\eta)/2$). 

On one hand, if the system is initialized in the AS, where the phases of the oscillators are randomly distributed in $[-\pi:+\pi]$,
and we apply the FA protocol, for sufficiently large $\lambda$-values we can observe a two cluster state where $p^+=p^-=0.5$ (i.e. $\eta=0$). This type of cluster can be considered as {\it balanced} for what concerns the distribution of the oscillators
with positive and negative natural frequencies in the two clusters. On the other hand,
as it will become clear in the following, if the network is initialized at a sufficiently large $\lambda < -\mu$,
with a percentage $0 \le \eta \le 1$ of oscillators with the same phase value $\theta_i = \theta_0$ and a fraction $1- \eta$ of oscillators
with randomly distributed phases in $[-\pi:+\pi]$, the oscillators will {\it spontaneously} reorganize in two clusters where $p^+=(1+\eta)/2$ and $p^-=(1-\eta)/2$. In particular, if we start from an initially FS state (corresponding to $\eta=+1$) and we 
apply the BA protocol for a coupling $-\mu > \lambda > \lambda^{(\pi)}$ (where $\lambda^{(\pi)}$ denotes the critical value where the $\pi$-transition occurs) the oscillators naturally reorganize in a two cluster state with $p^+=1$ and $p^-=0$. However, for $ \lambda < \lambda^{(\pi)}$ this two cluster state disappears and the system switches to the symmetric 
two cluster configuration with $p^+=0$ and $p^-=1$, that corresponds to $\eta=-1$. 
Therefore, to better identify these different configurations of the two cluster state, it is convenient, from now on, to 
identify them in terms of the value of the single parameter $\eta$. That represents the level of {\it unbalance} in the two clusters.

Once initialized the phases, the quasi-adiabatic simulations are performed 
by simulating the system in different steps 
at different values of the control parameter, let us say $\lambda$.
The paramter $\lambda$ is increased (decreased) by a small amount $\Delta \lambda$ at each step until
the desired maximal (minimal) value of $\lambda$ is reached.
At each step the simulation, performed by employing as initial condition the 
last configuration obtained from the previous step, lasts for a certain duration $T_s \simeq 200$, 
after discarding an transient $T_t \simeq 500$. For the first considered value of the coupling parameter, an extra
transient of duration $1000 - 10000$ is taken into account to initialize the system. 
 
To verify the validity of our simulations we performed also non-adiabatic simulations, by fixing
the parameters $\lambda$ and $\mu$ and by initializing the oscillators in some $\eta$-configuration;
also in this case a long transient $T_t \simeq 500$ is discarded before estimating the averages. 
 
The network evolution equations \eqref{eq:2} have been integrated by employing a 4th order Runge-Kutta scheme with fixed time step $dt = 0.01 - 0.001$. In presence of additive Gaussian noise of amplitude $\gamma$ we have employed a classical Heun integration scheme
with $dt=0.01$. Moreover, we have considered networks of size $N=100000$ or $N=10000$, usually with randomly or deterministically distributed natural frequencies, generated as explained in the previous sub-section. We have verified that essentially the same results are obtained by considering either deterministic or random distributed natural frequencies for $N=100000$ and $N=10000$ with $dt=0.01$ or $dt=0.001$.

\section{Mean-field Analysis}
\label{mean}

\subsection{Self-consistent Approach}

\begin{figure}
\centering
   \includegraphics[width=1\linewidth]{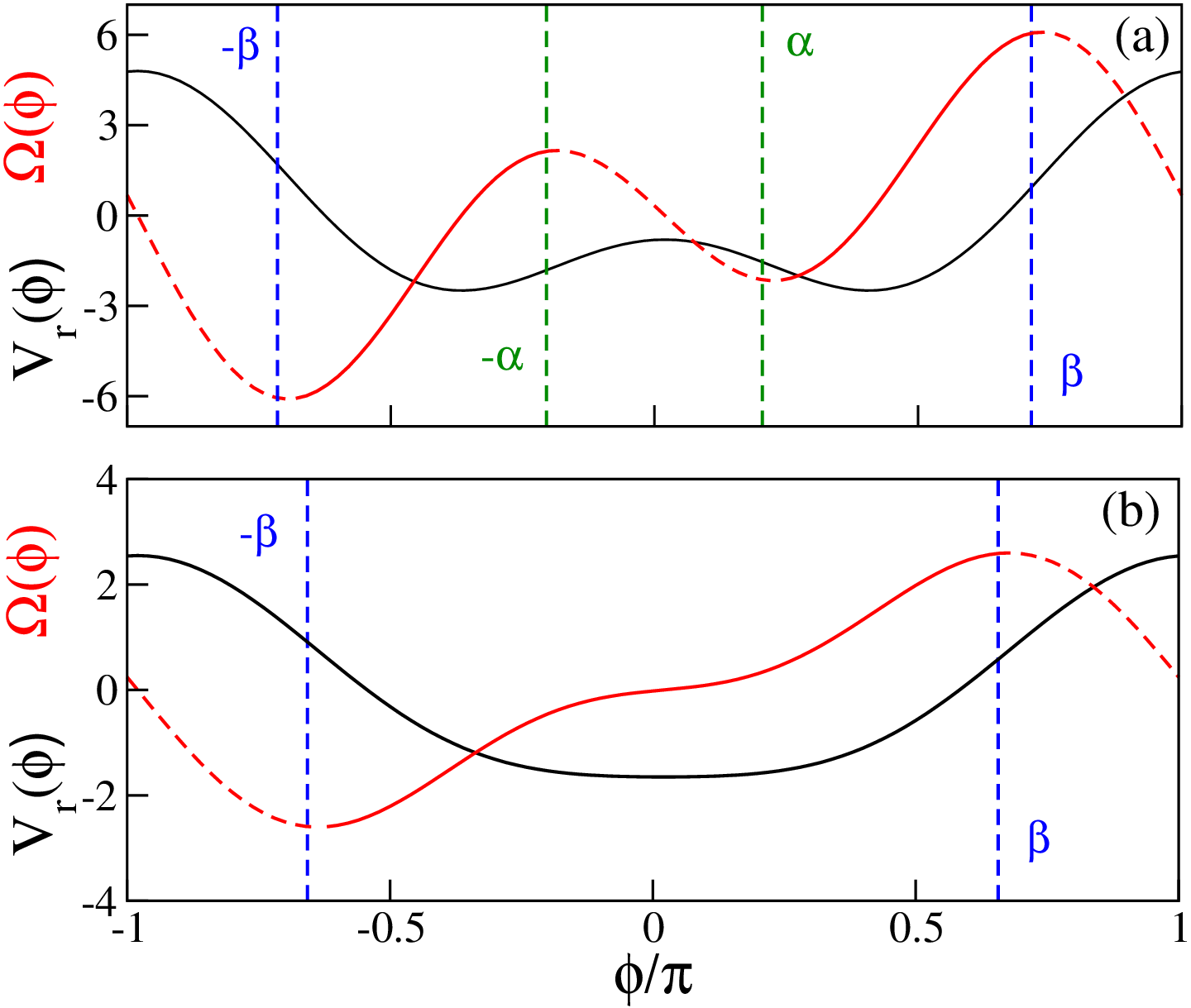}
    \caption{(a-b) Reduced potential $V_r(\phi)$ \eqref{eq:pot} and locked frequencies $\Omega(\phi)$ \eqref{locked} 
    versus the phase $\phi$. Black (red) lines refer to $V_r(\phi)$ ($\Omega(\phi)$),
    while dashed green (blue) vertical lines denote the angles $\pm \alpha$ ($\pm \beta$).
    The red solid (dashed) curves identify the stable (unstable) branches associated to phases locked oscillators.
    Parameters are set as $R=0.4$, $\lambda =+7$, $\mu=-50$ in (a) with $u=-0.35$ giving rise to a two wells potential,
    and $R=0.3$, $\lambda =+7$, $\mu=-20$ in (b) with $u=-1.16666$ corresponding to a single well potential.
     }
    \label{fig:potential}
\end{figure}

The order parameter $R$, in the mean-field limit, can be obtained self-consistently
as explained in the original work by Kuramoto \cite{Kuramoto2012}. In the present case,
since the oscillators are usually locked in two clusters, we will essentially follow
the approach developed in \cite{komarov2014} for a bi-harmonic coupling function.
 
In the partially synchronized regime (where $R > 0$),
we tipically observe that the clustered oscillators are uniformly rotating with a common angular velocity $\omega_c$.
Therefore, the evolution equation \eqref{eq:mf2} for a generic oscillator $\theta$ 
with an associated natural frequency $\omega$ can be rewritten in terms of the relative
phase $\phi = (\theta - \Psi) \in [-\pi:\pi]$ as follows:
\begin{equation}
\frac{d\phi}{dt} = \Omega -
     \lambda R \sin(\phi) - \frac{\mu}{2} R^2 \sin(2 \phi )    ;  
    \label{eq:mfbon}
\end{equation}
where $\Psi = \omega_c t$ is the global phase and $\Omega= \omega - \omega_c$ the relative natural frequency.

The above equation \eqref{eq:mfbon} represents the motion of an overdamped oscillator 
in a potential landscape given by
\begin{eqnarray}
V(\phi) &=& - \Omega \phi -  \lambda R \cos(\phi) - \frac{\mu R^2}{4} \cos(2 \phi ) \nonumber \\
&=& -\Omega \phi + V_r(\phi) \enskip ,
\label{eq:pot}
\end{eqnarray}
where the {\it reduced potential} $V_r(\phi)$  is symmetric for a change of the phase sign, i.e. $V_r(\phi)=V_r(-\phi)$.

The reduced potential $V_r$ always presents two coexisting minima whenever
\begin{equation}
 |u| = \left| \frac{\lambda}{\mu R} \right| < 1 \quad ,
\label{eq:u}
\end{equation}
otherwise it displays a single minimum \cite{komarov2014}.

For $|u|<1$ the potential $V_r(\phi)$ presents three extrema located at 
\begin{equation}
\phi =0 \enskip;\enskip  \phi=\pm \pi \quad and\enskip  \phi=  \pm {\bar \phi}= \pm \arccos(-u) \enskip,
\label{eq:extrema}
\end{equation}
since the phases $\pm \pi$ coincide. 
As shown in Fig. \ref{fig:potential} (a), for $|u|<1$ and a negative $\mu$-value, $V_r$ displays two maxima at $\phi=0$ and $\pm \pi$ and two symmetric minima of the same height at $\pm {\bar \phi}$. For $|u| \to 1$ the two minima merge in $\phi=0$ while this extremum changes its convexity becoming a minimum. Therefore, for $|u|>1$, we are left with a maximum at $\pm \pi$ and a minimum in $\phi=0$, see Fig. \ref{fig:potential} (b).

The frequencies of the locked oscillators can be obtained from the stationary solutions of \eqref{eq:mfbon}, given by
\begin{equation}
 \Omega = W(\phi,R) =  \lambda R \sin(\phi) + \frac{\mu}{2} R^2 \sin(2 \phi )  \enskip .
    \label{locked}
\end{equation}
These solutions are stable whenever $\partial W/\partial \phi = V^{"} (\phi) > 0$,
i.e. when the potential is concave in proximity of some minimum.
The curves $\Omega =  W(\phi, R)$  are shown in Fig. \ref{fig:potential} (a) and (b) for $|u|<1$ and
$|u|>1$, respectively: solid (dashed) red lines denote the stable (unstable) regions.
For $|u|<1$, the function $\Omega = W(\phi, R)$ presents extrema in correspondence of the angles 
\begin{equation}
\pm \alpha = \pm \arccos {\frac{-u + \sqrt{u^2 + 8}}{4}  }
\label{alpha}
\end{equation}
and
\begin{equation}
 \pm \beta = \pm \arccos{\frac{-u - \sqrt{u^2 + 8}}{4}  } \quad .
\label{beta}
\end{equation}
We have denoted the absolute value of the natural frequencies at the extrema as
$\Omega_1 = |\Omega(\pm \alpha)|$ and $\Omega_2 = |\Omega(\pm \beta)|$, while
the minimal frequency among the two is termed as ${\tilde \Omega}$.
For $u>1$ ($u < -1$) and $\mu < 0$, only the extrema located at $\pm \alpha$
($\pm \beta$) are present.

Looking at the curves $\Omega =  W(\phi, R)$ reported in Fig. \ref{fig:potential} (a)
for $|u| <1$, it is evident that the system always displays two stable branches,
which can be identified as follows:
the first  branch corresponds to phases (frequencies) in the interval
${\bf \Phi_1} = [-\beta : -\alpha]$  (with $\Omega \in [-\Omega_2:\Omega_1]$), while the second one to phases (frequencies) in the
interval ${\bf \Phi_2} = [\alpha:\beta]$ ($\Omega \in [-\Omega_1:\Omega_2]$).
As shown in Fig. \ref{fig:potential}) (a), 
usually there is a region of coexistence between the two stable branches for $ -{\tilde \Omega} \le \Omega \le {\tilde \Omega}$,
where oscillators with the same frequency $\Omega$ can be locked to 2 different phases.

However, for $u >  1$ ($u < -1$), the angles $\pm \beta$ ($\pm \alpha$) are no more defined
and only one stable branch of solutions ${\bf \Phi_0} = [-\alpha : \alpha]$ (${\bf \Phi_0} = [-\beta : \beta]$)
survives (see Fig. \ref{fig:potential} (b)).

The self-consistent equation for the order parameter in the thermodynamic limit
is analogous to the one for the Kuramoto model \cite{Kuramoto2012} and it can be  written as
\begin{equation}
R {\rm e}^{j \Psi_1} =  {\rm e}^{j \Psi_1} \enskip \int \int \enskip d \phi \enskip d \Omega 
\enskip \rho(\phi|\Omega) \enskip {\rm e}^{j \phi} g(\Omega)
\label{self}
\end{equation}
where $g(\Omega)$ is the distribution of the natural frequencies and $\rho(\phi|\Omega)$ is the conditional
probability distribution function characterizing the oscillator population. 
The oscillators can be divided in drifting or locked depending on their natural frequency.
 
If we denote with $W_{max}$ ($W_{min}$) the maximum (minimum)
of the function  $W(\phi, R)$ \eqref{locked}, by following \cite{komarov2015}, the locked (drifting) oscillators
are characterized by $W_{min} \le \Omega \le W_{max}$ ($\Omega > W_{max}$ and $\Omega < W_{min}$).
Moreover, the probability distribution $\rho_d$ for the drifting oscillators is proportional
to the inverse of their phase velocity \cite{Kuramoto2012}:
\begin{equation}
\rho_d (\phi|\Omega) = \frac{C}{|\Omega - W(\phi, R)|} \enskip;\enskip C = \int_{-\pi}^{+\pi} \frac{d \phi}{|\Omega - W|}
\enskip .
\label{rhod}
\end{equation}

\begin{figure*}
\centering
 \includegraphics[width=0.49\linewidth]{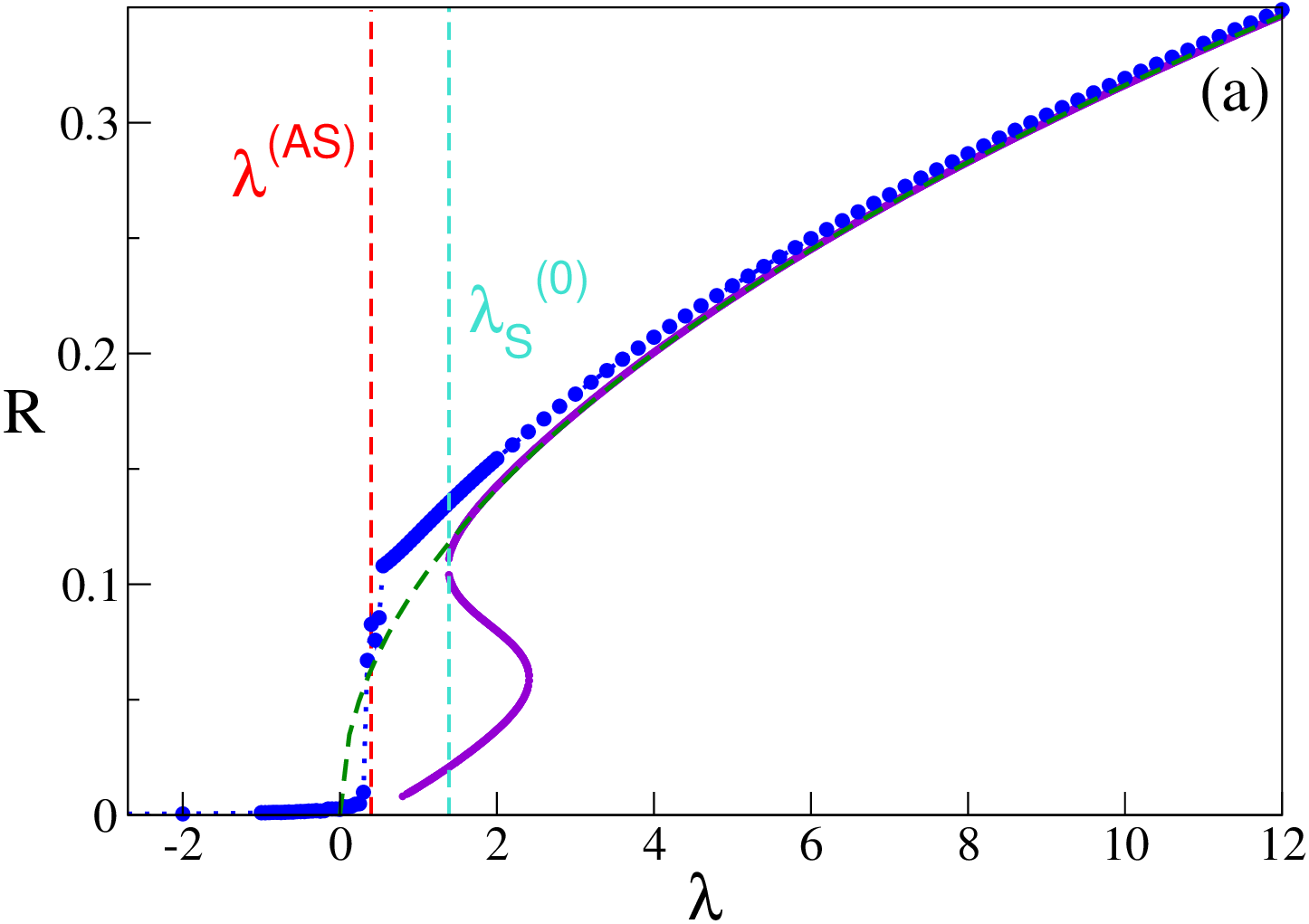}
 \includegraphics[width=0.49\linewidth]{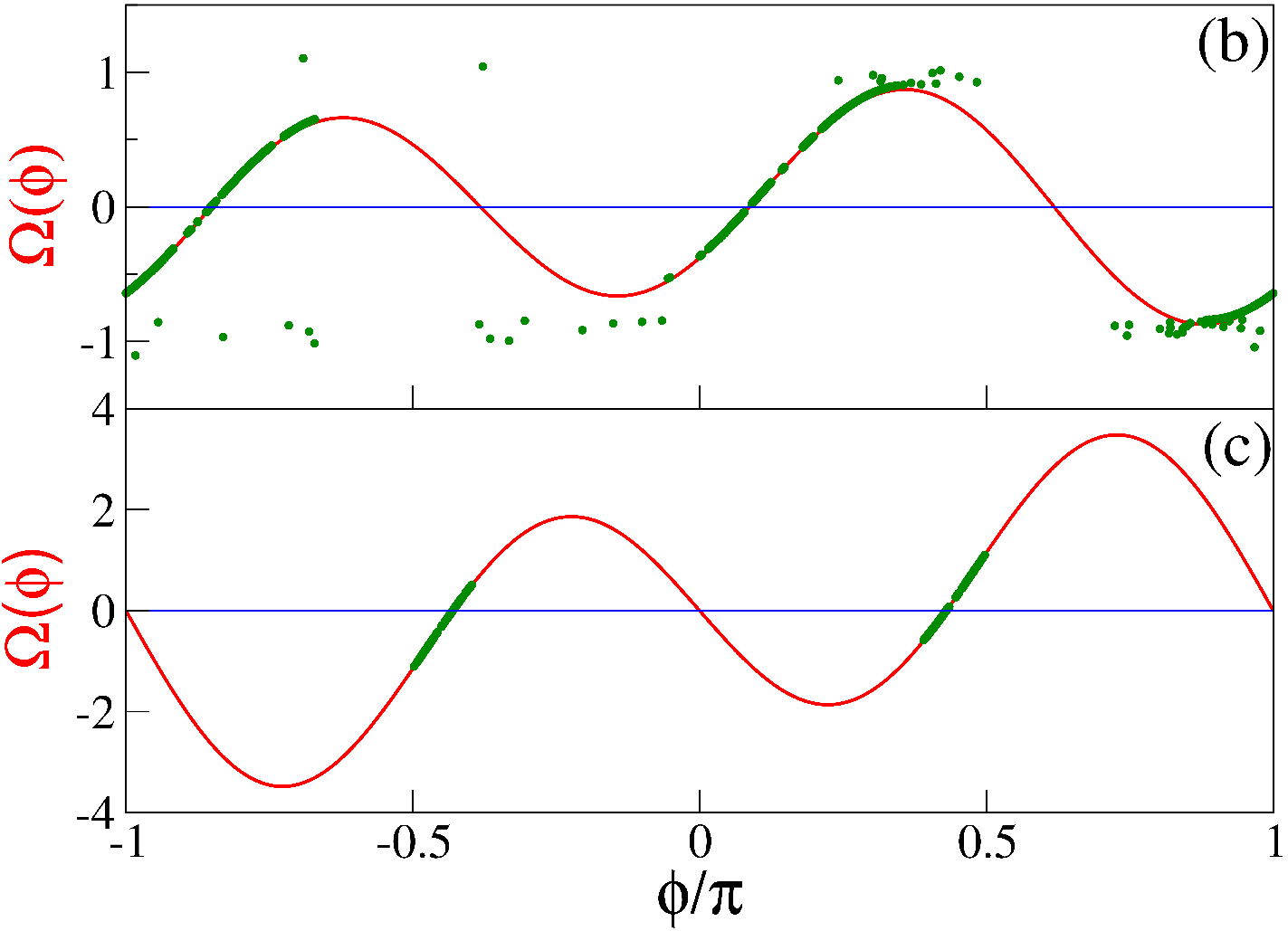}
	\caption{(a) $R$ versus $\lambda$ : the blue circles refer to 
	quasi-adiabatic simulations obtained by following the FA protocol.  The value reported for $R$ represents the average in time over a simulation time $T_s$. The magenta circles refer to the self consistent evaluation of the order parameter $R[0]$ by employing \eqref{R_neg} estimated by considering oscillators with positive and negative natural frequencies equally distributed in the two wells. The green dashed line denotes the approximation $R=\sqrt{\lambda/|\mu|}$ and the vertical red dashed line $\lambda^{(AS)}$. In panels (b) and (c) are reported snapshots of the natural frequencies $\omega_i$  (green circles) versus their phases $\phi_i$ together with the locked frequency curve $\Omega(\phi)$ \eqref{locked}  for  $\lambda=1.2$ (a) and $\lambda=5$ (b).
  The displayed results refer to $\mu=-100$, 
a deterministic Gaussian distribution of the natural frequencies with  $\Delta=0.25$,
and a network size $N=100000$. The adiabatic simulations have been performed with 
$\Delta \lambda = 0.05 - 0.2$, $T_t = 500$, $T_s=200$ and an integration time step $dt=0.01$.
	}
    \label{fig:uni_neg}
\end{figure*}

For $|u|<1$ we have two symmetric potential wells, 
therefore the distribution $\rho_l$ of the locked oscillators in the coexistence region can be written as
\begin{equation}
\rho_l (\phi|\Omega) = \frac{1}{2} \left[ \delta(\phi - \Phi_1(\Omega)) + \delta(\phi - \Phi_2(\Omega)) \right]
\enskip ,
\label{rhol_bi}
\end{equation}
where the oscillators are equally redistributed among the two branches.
Outside the coexistence region, the distribution $\rho_l$ is simply given by
\begin{equation}
\rho_l (\phi|\Omega) =  \delta(\phi - \Phi_x(\Omega))   \quad,\enskip x=1,2
\enskip ,
\label{rhol_uni}
\end{equation}
depending if the oscillator characterized by the phase $\phi$ is locked to the first or second branch.

In this case, the self-consistent expression for $R$ reads as
\begin{eqnarray}
R &=&  \left[ \int_{-\beta}^{-\alpha}  d W(\phi) S_1(W(\phi)) g(W(\phi)) \cos(\phi) \right. 
\nonumber \\
&+& \left. \int_\beta^\alpha  d W(\phi) S_2(W(\phi)) g(W(\phi)) \cos(\phi) \right] 
\nonumber \\
&+& \int_{U}  \int_{-\pi}^\pi d \Omega \enskip d \phi \enskip \frac{C g(\Omega) \cos(\phi)}{|\Omega - W(\phi)|} \enskip .
\label{R_neg}
\end{eqnarray}
where
\begin{equation}
d W(\phi) =   [ \lambda R \cos(\phi) + \mu R^2 \cos(2 \phi )] d\phi \enskip    .
\label{dom}
\end{equation}
We set $S_1 = S_2 = 1/2$ inside 
the coexistence region and $S_1 = S_2 = 1$ outside, without any loss of generality. 
The integration region $U = (-\infty, W_{min}) \cup (W_{max}, +\infty)$ that appears in the third integral in \eqref{R_neg}, is the frequency domain where the oscillators are drifting.

Since the two wells are symmetric we assume to have 50\% of the oscillators in each well. This assumption is usually well verified.
However, it is not guaranteed that the oscillators in each well have positive and negative natural frequencies equally distributed.
As a matter of fact, the percentage of oscillators with positive (negative) natural frequencies
in each well changes drastically the self-consistent values of the order parameter since the balanced distribution in the two wells is lost.
Accordingly to the definitions given in sub-section \ref{simprot},
we will refer to $R\equiv R[{\eta}]$ for a configuration with unbalance parameter $\eta$.
This corresponds to configuration with a percentage $p^+=(1+\eta)/2$ ($p^-=1-p^+$) of the oscillators 
with positive (negative) $\omega_i$ in the well 
with the minimum in $+{\bar \phi}$, while 
in the symmetric well at $-{\bar \phi}$ we have a percentage
$1-p^+$ ($1-p^-$) of oscillators with positive (negative) $\omega_i$.

For $|u| >1$ we have only one potential well, therefore the distribution  $\rho_l$ of the locked oscillators
is simply
\begin{equation}
\rho_l (\phi|\Omega) =  \delta(\phi - \Phi_0(\Omega))  
\enskip ,
\label{rhol_uni}
\end{equation}
and the self consistent expression for $R$ becomes
\begin{eqnarray}
R &=&   \int_{-\gamma}^{+\gamma}  d W(\phi) g(W(\phi)) \cos(\phi) 
\nonumber \\
&+& \int_{U}  \int_{-\pi}^\pi d \Omega d \phi \frac{C g(\Omega) \cos(\phi)}{|\Omega - W(\phi)|} \enskip .
\label{R_1well}
\end{eqnarray}
where $\gamma = \alpha$ ($\gamma = \beta$) for $u >  1$ ($u < -1$).
It should be noted that, for the parameter values considered in this paper, the contribution
of the drifting oscillators to  \eqref{R_neg} and \eqref{R_1well} is usually negligible,
as we have verified.

The self-consistent approach allows us to find coherent solutions of the system in the thermodynamic limit,
corresponding to finite values of the Kuramoto order parameter,
but not to determine their stability properties.

\subsection{Simple Approximations for $R$ in the Two Cluster Configuration}

When the oscillators are locked in a two phase cluster state, we can derive
simple but effective approximations for the order parameter $R$.
In particular, by assuming that the phases of the oscillators 
can only take two values $\theta_1 = \xi$ and $\theta_2=\xi + \Delta \Phi$,
it is easy to show that the order parameter is given by
\begin{equation}
R^{(a)} = \cos\left(\frac{\Delta \Phi}{2}\right) \enskip ;
\label{Ra}
\end{equation}
where $\Delta \Phi$ is the angular distance between the two clusters,
measured by considering the difference between the mean phase of the oscillators within each cluster.

\begin{figure*}
\centering
\includegraphics[width=0.49\linewidth]{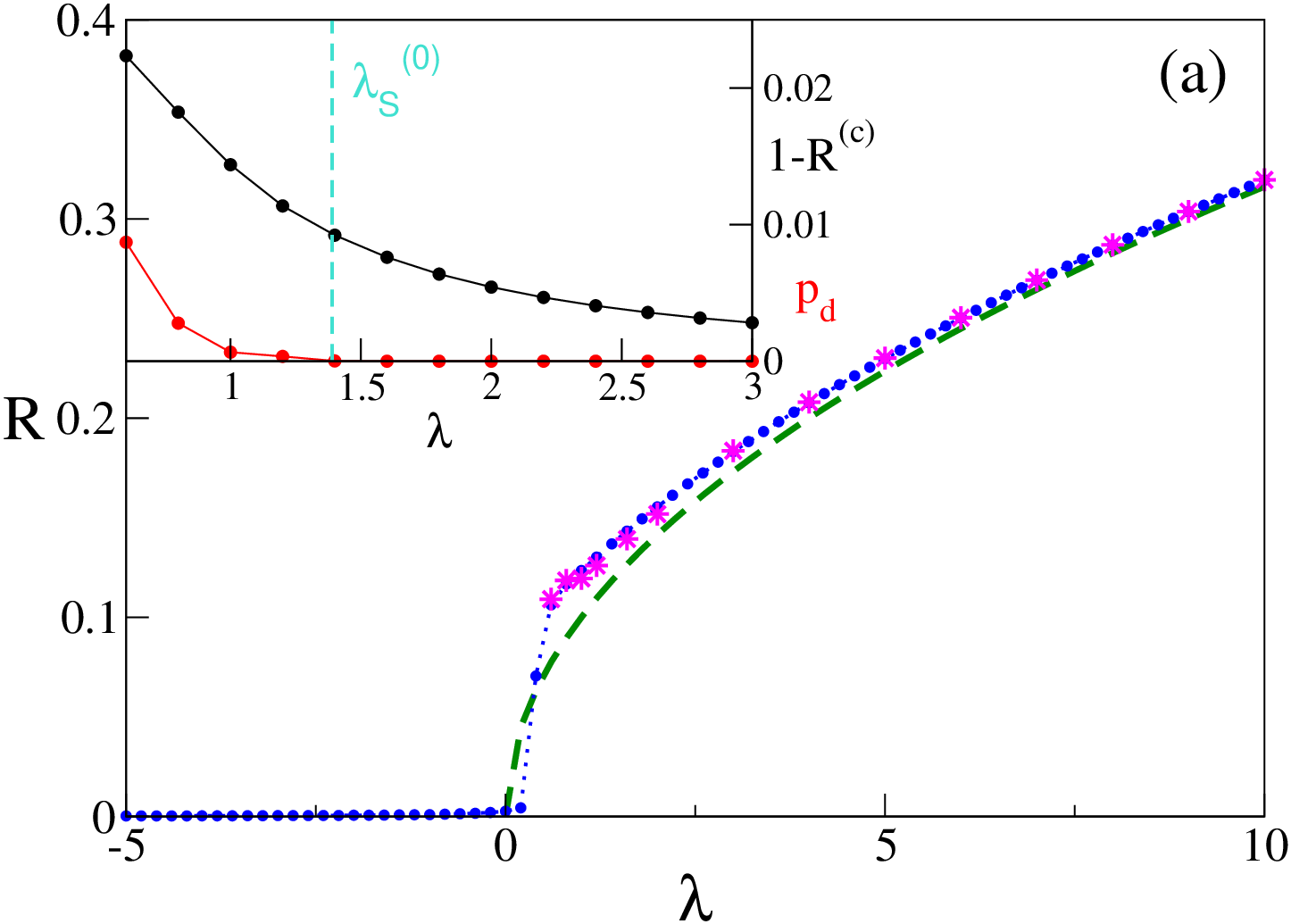}
\includegraphics[width=0.49\linewidth]{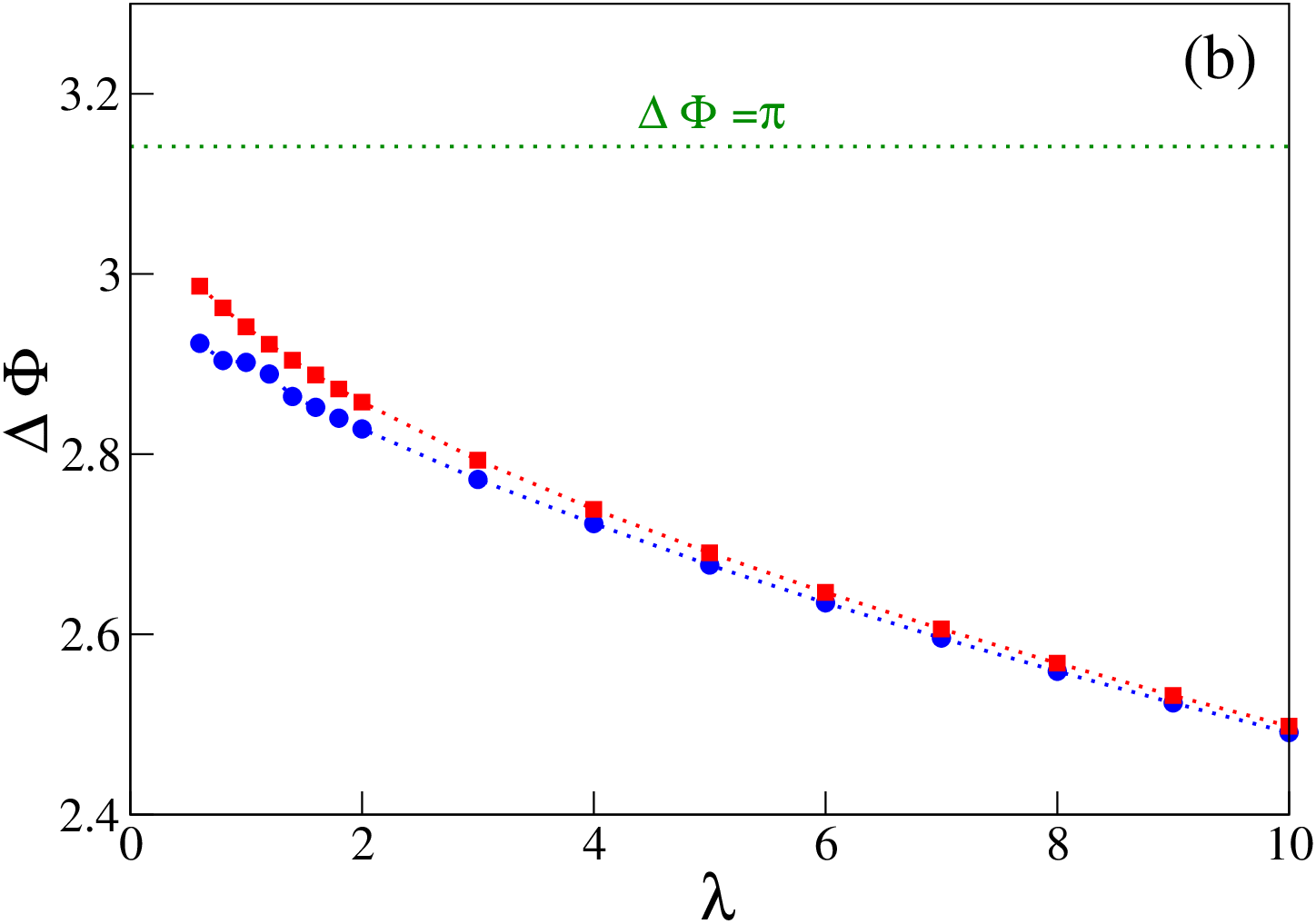}
 \caption{ (a) $R$ versus $\lambda$ : the blue circles refer to quasi-adiabatic simulations obtained by following the FA protocol; the green dashed line to the approximation $R^{(*)}$ \eqref{Rs} and the magenta stars to $R^{(a)}$ \eqref{Ra}. In the inset are reported the percentage of drifting oscillators $p_d$ (red circles) and
 $1-R^{(c)}$ (black circles) versus $\lambda$. The vertical green line denotes $\lambda_S^{(0)}$. (b) Angular distance  between the two clusters $\Delta \Phi$ as measured from simulations (blue circles) and as
 estimated with the expression $\Delta \Phi^{(*)} = 2  \arccos{(\sqrt{\lambda/|\mu|})}$ (red squares).
 The simulation results refer to the same parameters reported in Fig. \ref{fig:uni_neg}. 
}
\label{fig:angles_FA}
\end{figure*}

By employing the previous expression \eqref{Ra}, and by assuming that
the positions of the clusters correspond to the minima of $V_r$, whenever $|u| < 1$
one obtains the following self-consistent expression $R^{(a)} = \cos({\bar \phi}) = -u = \lambda/(|\mu| R^{(a)})$.
That leads to a further approximation for the order parameter, that reads as
\begin{equation}
R^{(*)} =  \sqrt{\frac{\lambda}{|\mu|}} \enskip ,
\label{Rs}
\end{equation}
where we have considered the angular distance among the clusters as $\Delta \Phi^{(*)} = 2 \arccos{\sqrt{\lambda/|\mu|}}$.
In the next section we will compare these simple estimations of $R$ with the numerical results.

To conclude this sub-section we introduce an order parameter measuring the
level of synchronization within each phase cluster, namely
\begin{equation}
R^{(c)} = \frac{1}{N^{(c)}} \left| \sum_{k=1}^{N^{(c)}} {\rm e}^{j \theta_k} \right|
\quad ;
\label{Nc}
\end{equation}
where $N^{(c)}$ is the number of oscillators contained in the considered cluster (potential well).
For a highly synchronized cluster one can verify that $R^{(c)} \simeq 1 - \sigma^2/2$, where $\sigma^2$ is the variance of the phases of the oscillators in the considered cluster.

\section{Numerical Investigations}

\begin{figure*}
\centering
 \includegraphics[width=0.49\linewidth]{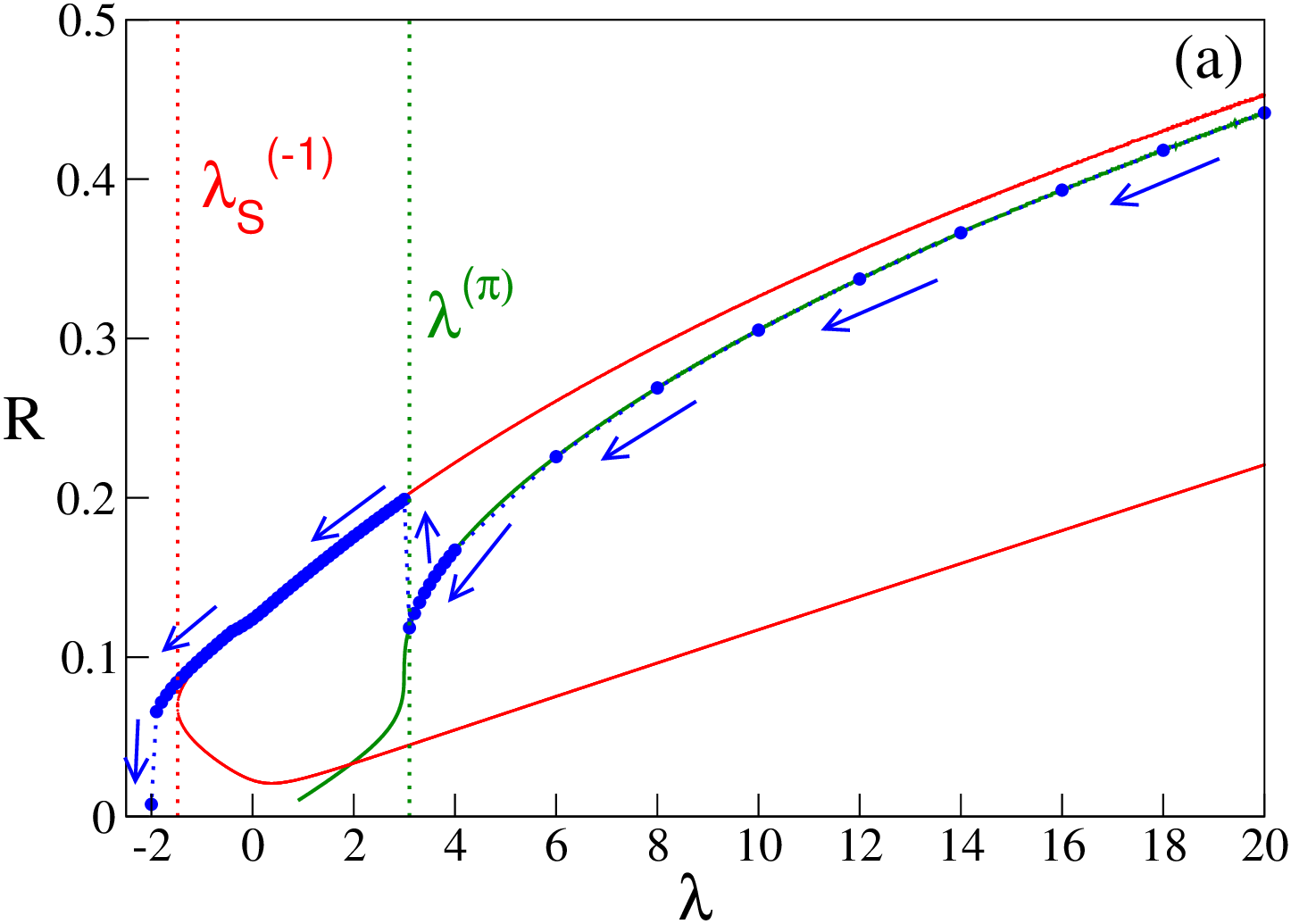}
 \includegraphics[width=0.49\linewidth]{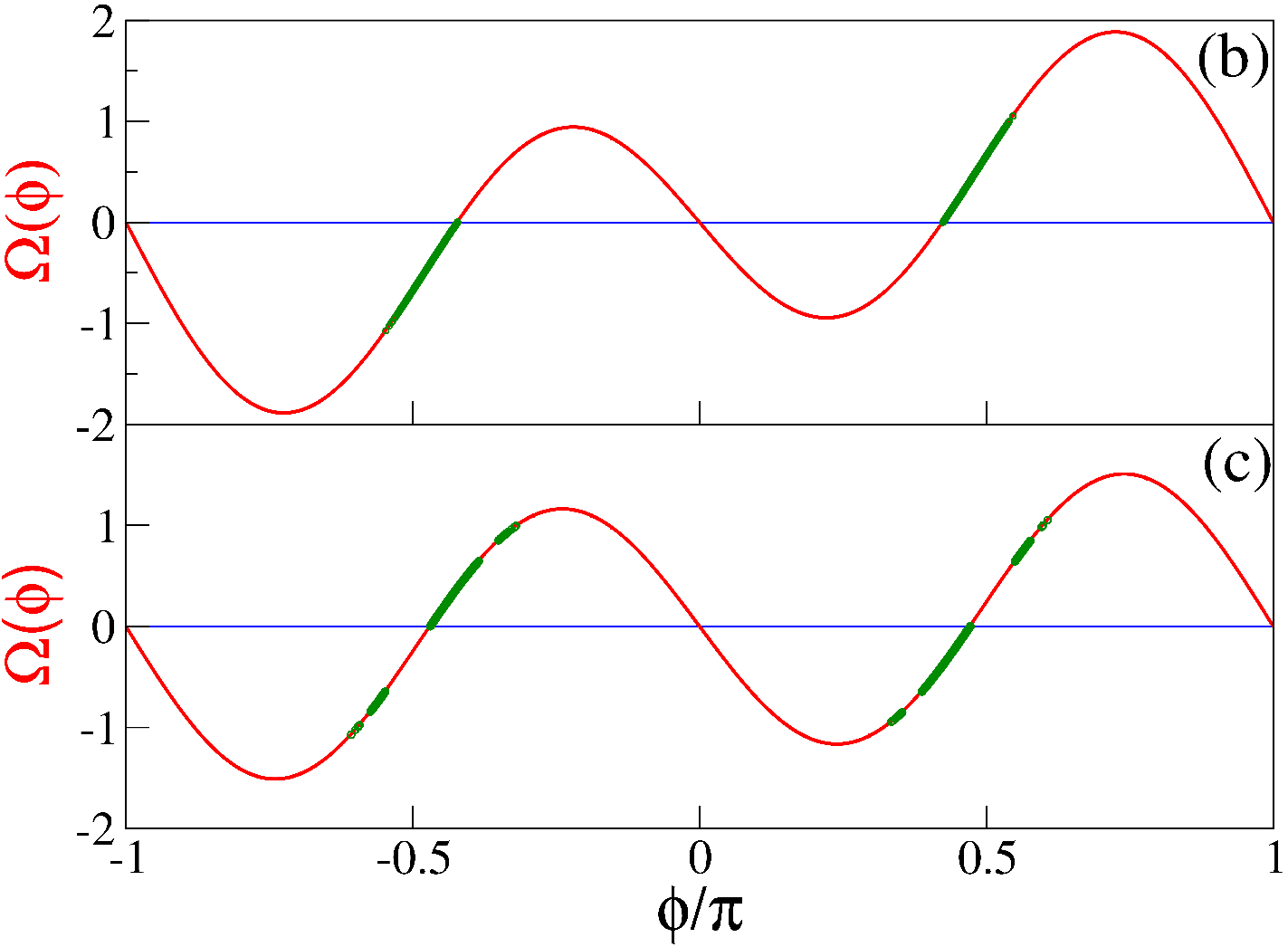}
	\caption{(a) $R$ versus $\lambda$ : the blue circles refer to 
	quasi-adiabatic simulations obtained by following the BA protocol. The value reported for $R$ represents the average in time over a simulation time $T_s$. The green line refers to the self consistent evaluation of the order parameter $R[+1]$ by employing \eqref{R_neg} estimated by considering oscillators with configuration $\eta=+1$, 
	and the orange line to $R[-1]$ with oscillators in the configuration symmetric configuration $\eta=-1$.
	  In panels (b) and (c) are reported snapshots of the natural frequencies $\omega_i$  (green circles) versus their phases $\phi_i$ together with the locked frequency curve $\Omega(\phi)$ \eqref{locked}  for  $\lambda=4.0$ (a) and $\lambda=1.5$ (b).
  The simulation results refer to the same parameters reported in Fig. \ref{fig:uni_neg} 
	}
    \label{fig:BA}
\end{figure*}

In the following,  we will characterize the synchronization and de-synchronization transitions
in terms of the order parameter $R$. If not stated otherwise, we intend for $R$ its time averaged value
and we fix the triadic interaction strength to $\mu=-100$.

\subsubsection{From Asynchronous to Partially Synchronized Regimes : increasing pair-wise interaction}

By following the FA protocol, it is possible to observe that
the asynchronous regime looses stability via a continuous transition in the proximity of
$\lambda^{(AS)} = \frac{2}{\pi g(0)}=\sqrt{8/\pi} \Delta \simeq 0.40 $ (red dashed line in Fig. \ref{fig:uni_neg} (a)),
corresponding to the transition point of the usual Kuramoto model.
This result is expected, since the triadic interaction contributes with
a term ${\cal O}(R^2)$ which is irrelevant for the linear stability of the asynchonous regime
\cite{strogatz1991}. The numerical estimation of $R$, reported in Fig. \ref{fig:uni_neg} (a)
for $N=100000$ (blue circles), reveals a clear jump
at $\lambda^{(AS)} \simeq 0.35-0.40$ as an effect of the emergence of a partial synchronization, followed by a second smaller jump at
$\lambda \simeq 0.55$ when the oscillators start forming a two cluster state, even though a still large part of them are not yet locked (see Fig. \ref{fig:uni_neg} (b)).
The oscillators are completely locked in the two clusters for $\lambda \ge 1.45$ only: an example is reported in Fig. \ref{fig:uni_neg} (c) for $\lambda=5$. This could be an example of a {\it tiered synchronization} transition in absence of delay \cite{skardal2022}
or adaptativity \cite{rajwani2023}.

In Fig. \ref{fig:uni_neg} (a) it is also reported the comparison with the self-consistent solution $R[0]$ \eqref{R_neg},
where the phase oscillators with positive and negative natural frequencies are equally distributed
among the two clusters, corresponding to the balanced configuration $\eta=0$. As observable from the figure,
a branch of the self-consistent solutions, in reasonable agreement with the numerical data, emerges only beyond
$\lambda_S^{(0)} \simeq 1.39$, where a saddle-node bifurcation occurs (the super-script $(0)$ stands for the balanced configuration $\eta=0$).
The emergence of this self-consistent branch is related to the onset of a fully synchronized two cluster state,
where the oscillators are completely locked within the
two wells displayed by the potential $V_r$ (see Fig. \ref{fig:uni_neg} (c)).
This transition is confirmed whenever estimating the percentage of drifting oscillators $p_d$ and the level of synchronization within each
cluster, as measured by $R^{(c)}$ \eqref{Nc}. Indeed, as shown in the inset of Fig. \ref{fig:angles_FA} (a), $p_d$ drops to zero for $\lambda \geq \lambda_S^{(0)}$, while the oscillators within each clusters, even if they are not all locked, always present a level of synchronization extremely high ($R_c \ge 0.98$ already for $\lambda > 0.55$). Based on the latter observation, one expects that the simple approximation given by $R^{(a)}$ is a good estimation of the Kuramoto order parameter obtained from the simulations results.
Indeed, as shown in Fig. \ref{fig:angles_FA} (a), this is verified already for
$\lambda > 0.55$, thus indicating that the contribution of the drifting oscillators is always negligible.

For what concerns the self-consistent solution $R[0]$, initially this
slightly under-estimates the numerical results and the agreement becomes optimal only at larger $\lambda$. The origin of this small discrepancy could be understood by considering the approximation $R^{(*)}$, obtained by assuming that 50\% of the oscillators are locked exactly at $+ {\bar \phi}$ while the remaining 50\% exactly at $- {\bar \phi}$.
As evident from Fig. \ref{fig:uni_neg} (a), $R^{(*)}$ (green dashed line) coincides with the
self consistent solution (violet symbols) for $\lambda \ge \lambda_S^{(0)}$.  
Therefore the distribution of the phases of the locked oscillators reported in \eqref{locked}, 
taken into account in the self-consistent approach,
seems irrelevant for the estimation of the order parameter.
However, this is true for the balanced configuration, where the 
natural frequencies are symmetrically distributed around 
their center of mass located at $\Omega(\pm {\bar \phi}) \equiv 0$.
This is not true for unbalanced configurations, as we will see in the following.

The difference among $R^{(a)}$ and $R^{(*)}$ can be understood by considering the angular
distance among the clusters, which can be directly estimated via the approximation
$\Delta \Phi^{(*)} = 2  \arccos{(\sqrt{\lambda/|\mu|})}$. As shown in 
Fig. \ref{fig:angles_FA} (b), $\Delta \Phi^{(*)}$
slightly overestimates the actual distance for $\lambda < 5$. 
Therefore the clusters initially stay at an
angular distance slightly smaller than $2 {\bar \phi}$, which implies that $R^{(a)} > R^{(*)}$.
The origin of this difference is not clear; it could be due to finite size and time
effects, that are not considered neither in the self-consistent approach nor
in the simple approximation given by $R^{(*)}$.

\subsubsection{From Partially Synchronized to Asynchronous Regime: decreasing pair-wise interaction }
\label{desynch}

By following protocol BA, we now initialize, at some large $\lambda$ value, all the phase oscillators with the
same phase $\phi_0$  and we decrease the pair-wise
interaction quasi-adiabatically. As shown in Fig. \ref{fig:BA} (a), the order parameter
decreases smoothly with $\lambda$ until $\lambda^{(\pi)} \simeq 3.1$, where it is possible to observe
a finite jump to a higher value: this discontinuous transition
has been previously denoted as  $\pi$-transition \cite{carballosa2023}.
Further decreasing $\lambda < \lambda^{(\pi)}$ leads
to a further smooth reduction of $R$ until $\lambda^{(D)} = -2$, where the system
completely de-synchronizes.

To better understand the $\pi$-transition we consider the configurations of the oscillators
just before such transition at $\lambda=4$ (Fig. \ref{fig:BA} (b)) and
after the transition at $\lambda=1.5$ ( Fig. \ref{fig:BA} (c)). 
For $\lambda=4$ the oscillators are completely locked in the two potential
wells, with all the oscillators with positive (negative) $\omega_i$
in the well located at positive (negative) $\phi$, which corresponds to the configuration previously denoted as $\eta = +1$.
At $\lambda=1.5$ the situation is almost symmetric, with almost all the oscillators
with negative (positive) $\omega_i$ locked at positive (negative) $\phi$. Thus,
apart for a few oscillators, this corresponds to a $\eta=-1$ configuration.

These observations are confirmed by considering the self-consistent solutions
$R[+1]$ ($R[-1]$) obtained by employing Eq. \eqref{R_neg} with oscillators
organized as in configuration $\eta=+1$ ($\eta=-1$). Indeed,
as shown in Fig. \ref{fig:BA} (a), the results of the
self consistent approach $R[+1]$ (green solid line) perfectly coincide with the numerical data 
(blue circles) for $\lambda \ge \lambda^{(\pi)}$, while at $\lambda < \lambda^{(\pi)}$ the numerical data jump on the $R[-1]$ curve (red solid line).
In particular, the $R[+1]$  and $R[-1]$ solutions present a branch that looses stability 
due to a saddle-node bifurcation at $\lambda^{(\pi)} \simeq 3.1$ and $\lambda_S^{(-1)} \simeq -1.48$, respectively
\cite{note1}.

\begin{figure}
\centering
 \includegraphics[width=0.95\linewidth]{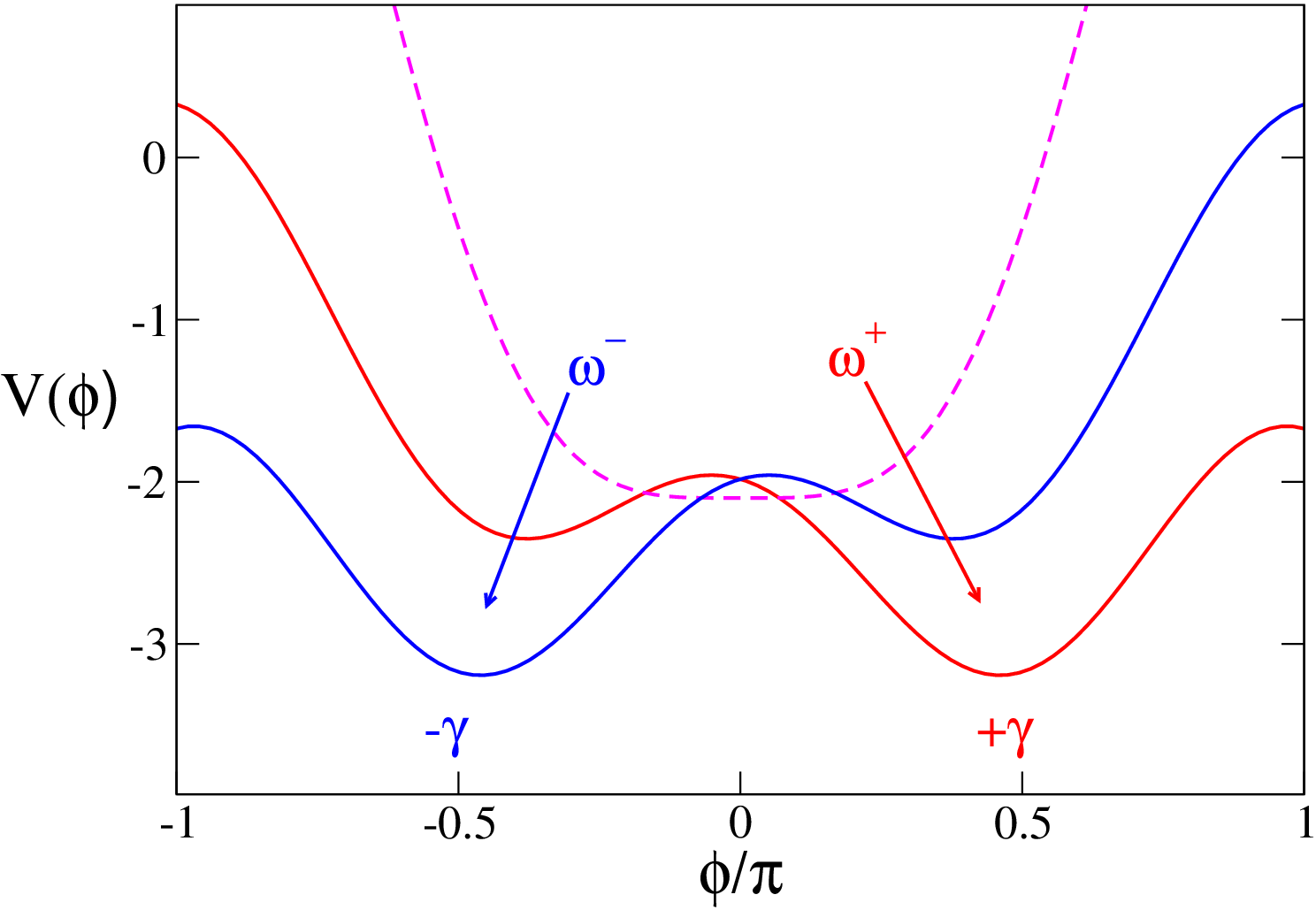}
	\caption{Mechanism leading to potential well selection from a FS at some large
	$\lambda$ for $\mu < 0$. The magenta dashed line is a sketch of the potential $V(\phi)$ for $\lambda > - \mu$ revealing a single potential well. For $\lambda < -\mu$ two potential wells emerge, but for oscillators with $\omega_i >0$ ($\omega_i<0$) the minimum located at  $=\gamma$ is lower (higher) than that at $-\gamma$. The red (blue) solid curve represents
sketch of  $V(\phi)$ for $\omega_i>0$ ($\omega_i <0$).  
	}
    \label{fig:decision}
\end{figure}

Let us now try to explain the physical origin of the two configurations visited
by the oscillators before and after the $\pi$-transition. The oscillators are initially
set at some large value of $\lambda$ in a FS configuration corresponding to $\theta_i=\theta_0$.
For the phase invariance of the dynamical equations  we can set $\theta_0=0$.
Due the sign of their natural frequencies, the oscillators
see two different potential profiles $V(\phi)$ \eqref{eq:pot}.
As shown in Fig. \ref{fig:decision}, the oscillators with $\omega_i > 0$ ($\omega_i < 0$)
will migrate towards the minimum located at some positive phase value $+\gamma$  (negative
phase value $-\gamma$) since this corresponds to their minimal energy.
Therefore, almost immediately after the simulation starts with fully synchronized oscillators,
they split in the two potential wells, thus taking the configuration
$\eta=+1$. However, also the symmetric configuration $\eta=-1$ is admissible with all
the oscillators with $\omega_i>0$ ($\omega_i <0$) in the well located at negative (positive)
phase $-\gamma$ ($+\gamma$), despite it is not the energetically favorite one.

  \begin{figure*}
\centering
 \includegraphics[width=0.49\linewidth]{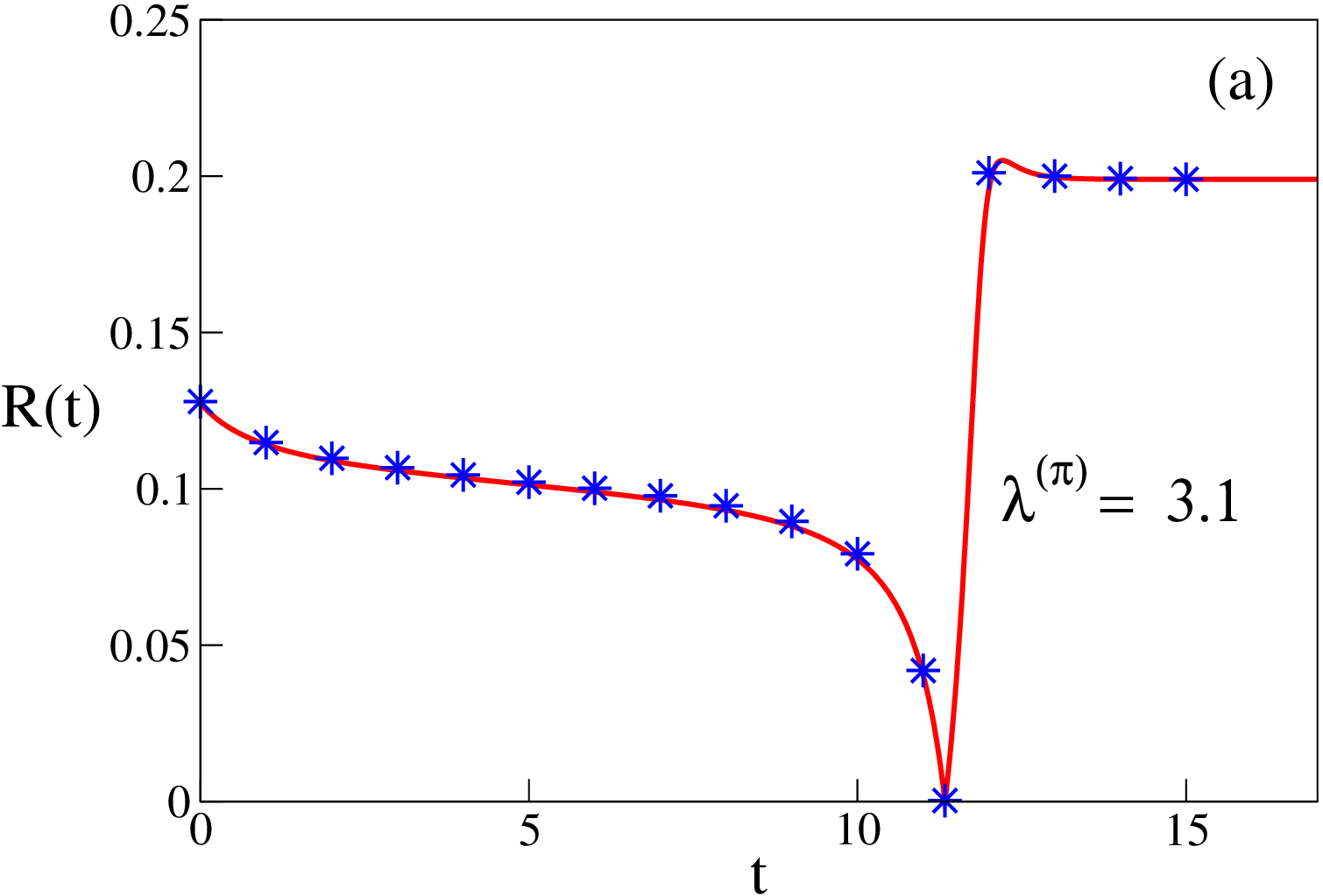}
 \includegraphics[width=0.46\linewidth]{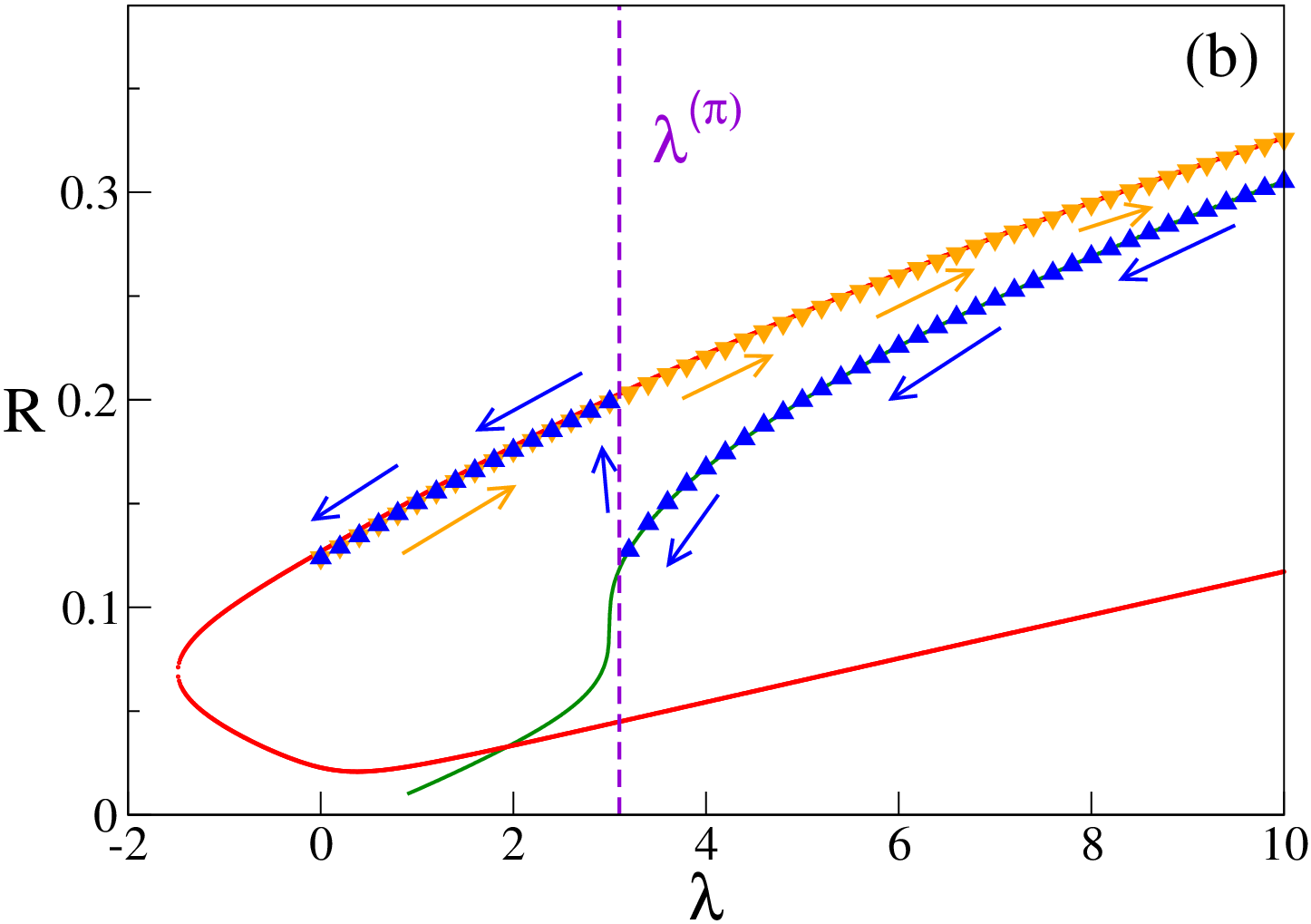}
	\caption{(a) Instantaneous $R$ value versus time $t$ at $\lambda^{(\pi)} \simeq 3.1$ :
	simulation data (red line) and the approximation  $R^{(a)}$ (blue stars). (b) $R$ versus $\lambda$.
	The symbols refer to quasi-adiabatic simulations : blue left 
	(orange right) triangles  have been obtained by following the BA (FA) protocol. For FA the starting 
	configuration is the one obtained via the BA protocol at $\lambda=0$, therefore the initial condition is not in the AS.
	The reported  values represent the time average over an interval $T_s$. The green line refers to the self consistent evaluation of the order parameter $R[+1]$, by employing \eqref{R_neg} estimated by considering oscillators with configuration  $\eta=+1$ while the red line refers to
	$R[-1]$ with oscillators in the  symmetric configuration.  
  The simulation results refer to the same parameters employed in Fig. \ref{fig:uni_neg} 
	}
    \label{fig:tipping}
\end{figure*}

At the $\pi$-transition one observes that, as soon as $\lambda \le \lambda^{(\pi)}$,
the $\eta=+1$ configuration becomes unstable, as a consequence of fact that the angle among the
two clusters $\Delta \Phi \to \pi$ very rapidly and, consequently, $R \to 0$
(see Fig. \ref{fig:tipping} (a)). Therefore the potential $V_r(\phi)$, that is proportional to $R$,
also vanishes. However the oscillators remain always clusterized in a 2 cluster configuration,
as testified by the fact that the approximation $R^{(a)}$ (blue stars) reproduces quite well the time
evolution of $R$ before and after the {\it catastrophic} event, as shown in Fig. \ref{fig:tipping} (a).
After the instantaneous vanishing of the potential, the oscillators reorganize in the
$\eta=-1$ configuration, which represents the only stable configuration remaining for
oscillators organizing in two clusters, each one containing oscillators with only
positive or negative natural frequencies.
Indeed, the order parameter $R$ readily returns to a finite value, even higher than before the $\pi$-transition,
corresponding to a smaller angle $\Delta \Phi$.
The $\pi$-transition can be interpreted as a tipping point: this is confirmed by the fact that it is not possible to come back to the
previous configuration, after the transition is occurred, by simply increasing  the pair-wise coupling, since the system remains in the branch of solutions corresponding to  $\eta=-1$.
This is numerically demonstrated in Fig. \ref{fig:tipping} (b), where $\lambda$ is adiabatically decreased from
a value of 10 to 0  following a BA protocol and then increased back from 0 to 10 following a FA protocol.
It is important to notice here that the initial condition for the FA protocol at $\lambda=0$ is the
final configuration of the previous BA protocol and not an AS, as in the standard case.
During the decrease of $\lambda$, the value of $R$ (blue left pointing triangles) first follows the self-consistent solution $R[+1]$, then, at $\lambda^{(\pi)}$, it jumps on the branch $R[-1]$ and remains there until $\lambda=0$. If now $\lambda$
is increased by following the FA protocol, the oscillators always remain in the
$\eta=-1$ configuration, as shown by the orange right pointing triangles in Fig. \ref{fig:tipping} (b).

  \begin{figure*}
\centering
 \includegraphics[width=0.48\linewidth]{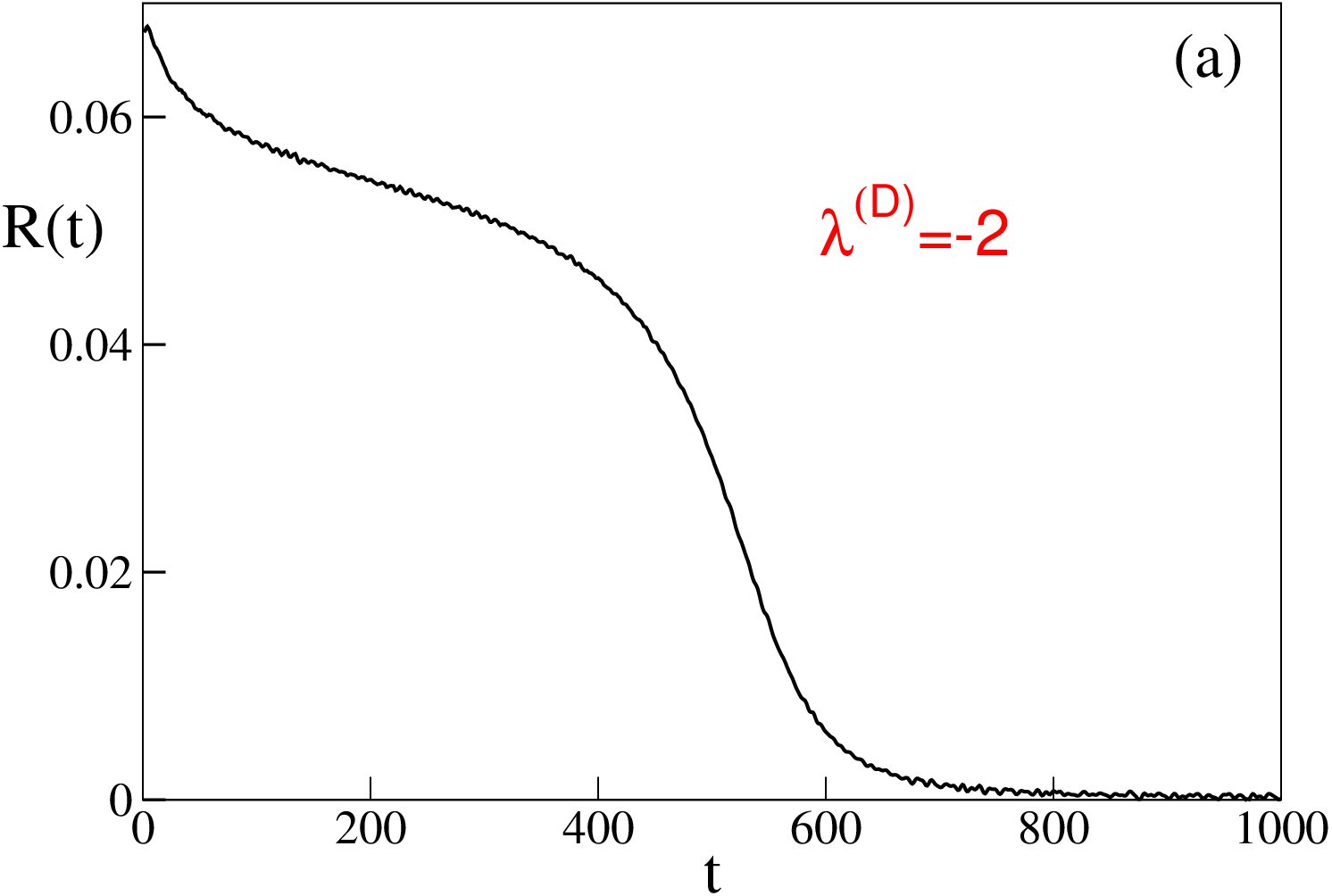}
 \includegraphics[width=0.47\linewidth]{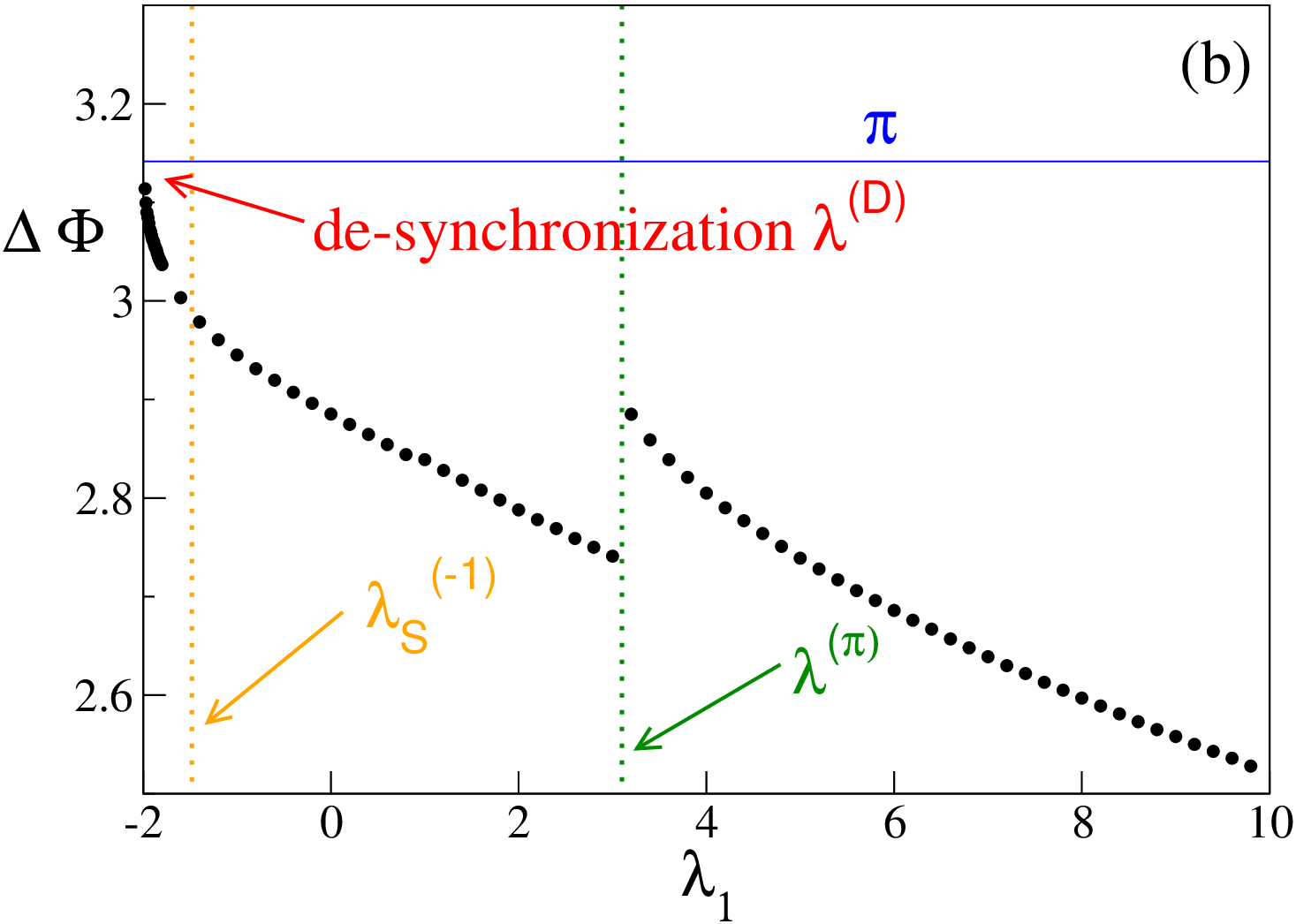}
	\caption{ (a) Instantaneous $R(t)$ value versus time $t$ at $\lambda = -2$. (b) The angular distance among the two clusters $\Delta \Phi$ versus $\lambda$. The dotted green (orange) vertical lines refer to the values $\lambda^{(\pi)} \simeq 3.1$ ($\lambda_S^{(-1)} \simeq -1.48$)	 ,
	while the horizontal blue line refers to the angle $\pi$.
  The simulations have been performed with the same parameter values employed in Fig. \ref{fig:uni_neg}.
	}
    \label{fig:desynch}
\end{figure*}

Let us now return to the final fate of the partially synchronized state after the $\pi$-transition
occurs. As shown in Fig. \ref{fig:BA} (a), for decreasing $\lambda$, the numerically estimated order parameter
$R$ follows the curve $R[-1]$ until the saddle-node bifurcation at $\lambda_S^{(-1)}$.
However, even beyond  $\lambda_S^{(-1)}$, the oscillators remain clusterized
in the same configuration until $\lambda^{(D)} = -2$, where they finally completely
de-synchronize. The transition at $\lambda^{(D)}$ occurs on a much
longer time scale with respect to the $\pi$-transition. As shown in
Fig. \ref{fig:desynch} (a), $R$ slowly and smoothly approaches the zero value where
it remains after the transition occurs. The different nature of the transition
is confirmed by considering the angle $\Delta \Phi$ between the two clusters
as a function of $\lambda$. As shown in Fig. \ref{fig:desynch} (b),
by decreasing $\lambda$, the angle tends towards $\pi$ and
it exhibits a discontinuity at $\lambda^{(\pi)}$. Indeed at the $\pi$-transition, as
already mentioned, $\Delta \Phi$ reaches istantaneously  the angle $\pi$,
corresponding to the two clusters in anti-phase. However, immediately after,
the two clusters state reforms with a symmetric configurations associated with a smaller angle,
corresponding to a larger $R$ value. By further decreasing $\lambda$,
the angle $\Delta \Phi$ smoothly approaches $\pi$ and the anti-phase
configuration is finally reached at $\lambda^{(D)}$. The discrepancy among the
self-consistent approach that forecasts a saddle-node bifurcation at  $\lambda_S^{(-1)}$
and the actual value $\lambda^{(D)}$ where the two cluster state disappears
can be due to the finite duration of the simulations and the presence of extremely
long relaxation times.

Before concluding this sub-section it is important to stress that the
values of $R$ obtained by following the BA protocol
(blue circles in Fig. \ref{fig:BA} (a)) can be also obtained, at any $\lambda$,
by starting with all the oscillators in a FS configuration, without
any need of the adiabatic continuation (data not shown).
By varying the percentage $\eta > 0$ of initially synchronized
oscillators the results will change, as discussed in the following in sub-section \ref{generalizations}.

\subsubsection{Scaling of the results with the model parameters}
\label{scaling}

In this sub-section we will examine the dependence of the transition on the width $\Delta$ of the (Gaussian) natural frequency distribution,
for both FA and BA protocols. In the latter case we will also examine the dependence on the triadic interaction strength $\mu$.

\begin{figure*}
    \centering
    \includegraphics[width=0.49\linewidth]{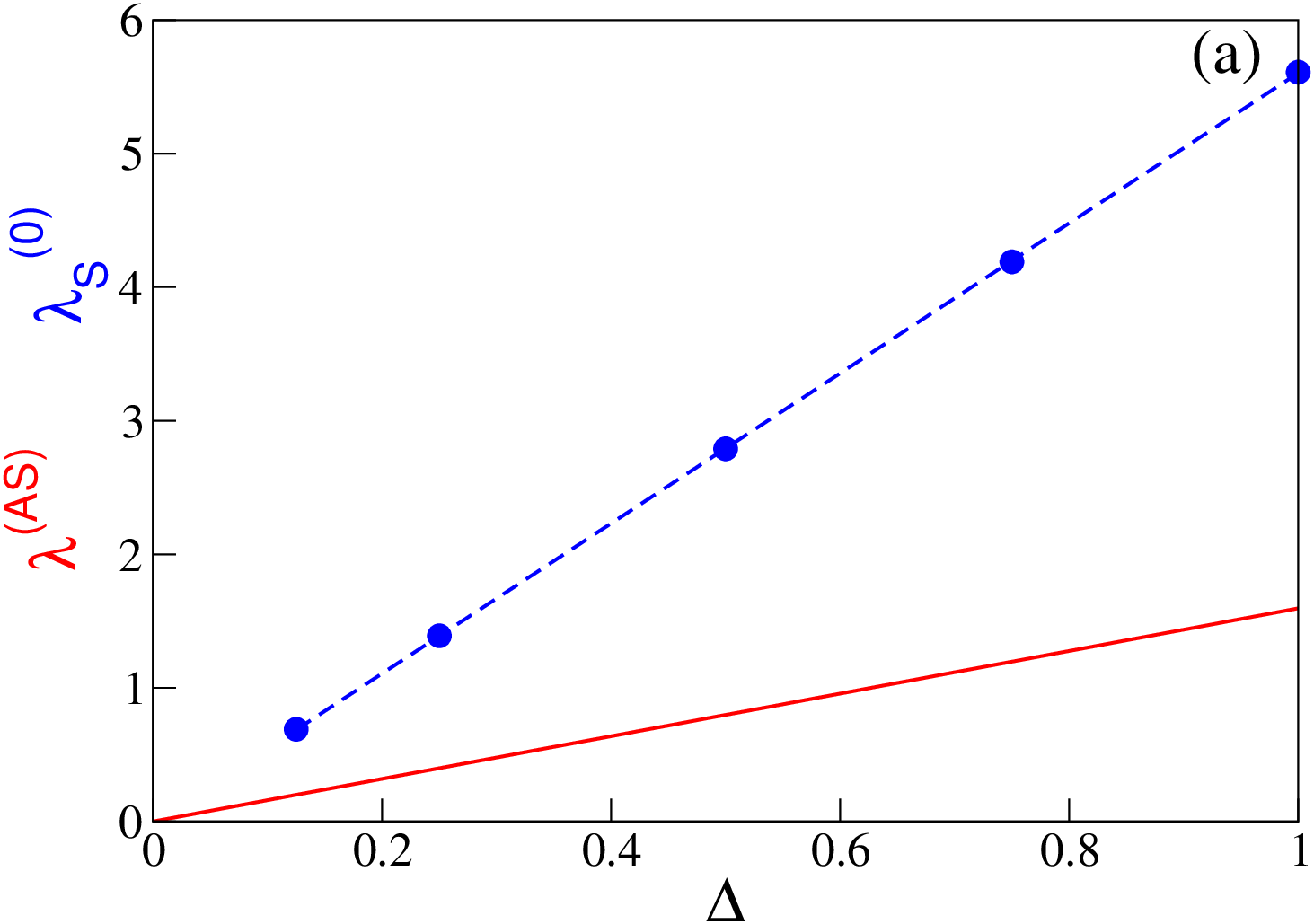}
    \includegraphics[width=0.49\linewidth]{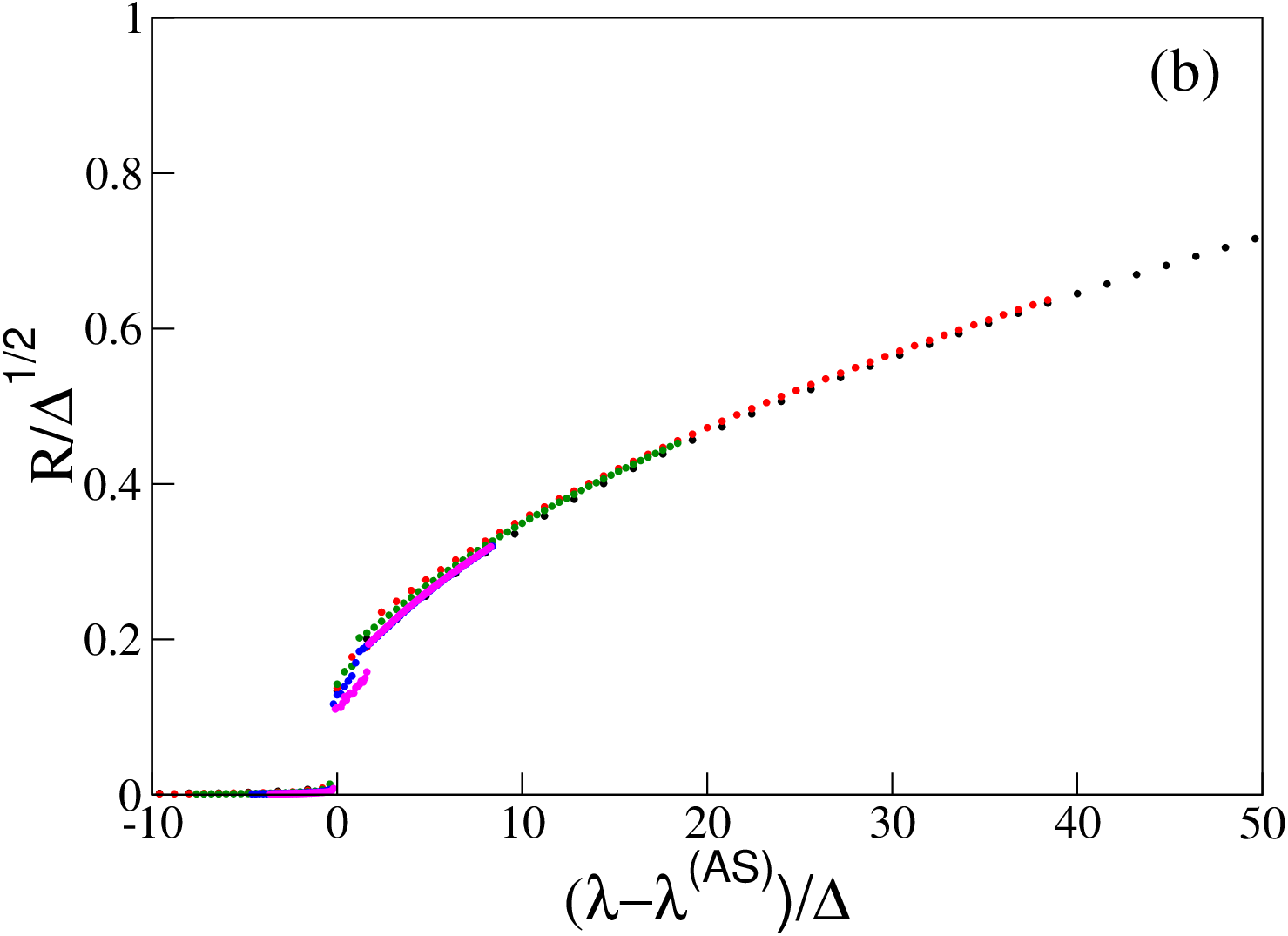}
    \caption{(a) Linear scaling with $\Delta$ for $\lambda^{(AS)} =\sqrt{8/\pi} \Delta$  (red line) and
    $\lambda_S^{(0)}$ data obtained from the self-consistent approach (blue circles).
    The dashed blue line refers to a linear fitting to the data   giving 
    $\lambda_S^{(0)} =-  0.0157+5.6185 \Delta$. (b)    
    Rescaled order parameter $R/\Delta^{1/2}$ as a function of the rescaled pair-wise interaction strength $\lambda$/$\Delta$.
    Different colored curves correspond to adiabatic simulations performed by following the FA protocol for different $\Delta$ values : namely, black ($\Delta=0.125$), red ($\Delta=0.25$), green ($\Delta=0.50$), blue ($\Delta=1.0$) and magenta ($\Delta=2.0$).
 Other parameters: $N = 100000$, $\mu = -100$, $\Delta\lambda = 0.20$, $dt = 0.01$, $T_t = T_a = 500$.}
    \label{fig:FA_Scaling}
\end{figure*}

Let us start considering the results obtained for the FA protocol. For the usual Kuramoto model, the critical coupling corresponding to the destabilization of the asynchronous state grows linearly with $\Delta$ as $\lambda^{(AS)} = \sqrt{8/\pi} \Delta$. Also in the present case we expect to observe the same behaviour for the same $\lambda^{(AS)}$, since the higher-order interaction depends on $R^2$ and does not contribute to the linear stability of the asynchronous regime.
However, we do not have a scaling prevision for $\lambda_S^{(0)}$, where the cluster state emerges abruptly at a saddle-node bifurcation,
according to the self-consistent approach. In Fig. \ref{fig:FA_Scaling} (a), we report 
$\lambda_S^{(0)}$ versus $\Delta$ and we observe that the self-consistent results are well 
reproduced by a linear fitting, namely  $\lambda_S^{(0)} =-0.0157+5.6185 \Delta$.
Since the intercept is definitely small, we can safely assume that also $\lambda_S^{(0)}$
is proportional to $\Delta$.

The previous results suggest that the pair-wise coupling scales as $\lambda = \Delta {\tilde \lambda}$.
Therefore, by considering the approximation $R^{(*)}$ reported in \eqref{Rs}, that
was a reasonable approximation for the results obtained with the FA protocol,
we obtain the following scaling law for the order parameter
\begin{equation}
{\bar R} = \frac{R}{\Delta^{1/2}} \propto \sqrt{{\tilde \lambda} - {\tilde \lambda}^{(AS)}} \quad {\rm where} \quad
{\tilde \lambda} = \frac{\lambda}{\Delta} \enskip .
\label{scalin_FA}
\end{equation}
Indeed, as shown in Fig. \ref{fig:FA_Scaling} (b), this scaling law can be considered
as reasonably verified for $0.125 \le \Delta \le 2.0$.

\begin{figure*}
    \centering
    \includegraphics[width=0.47\linewidth]{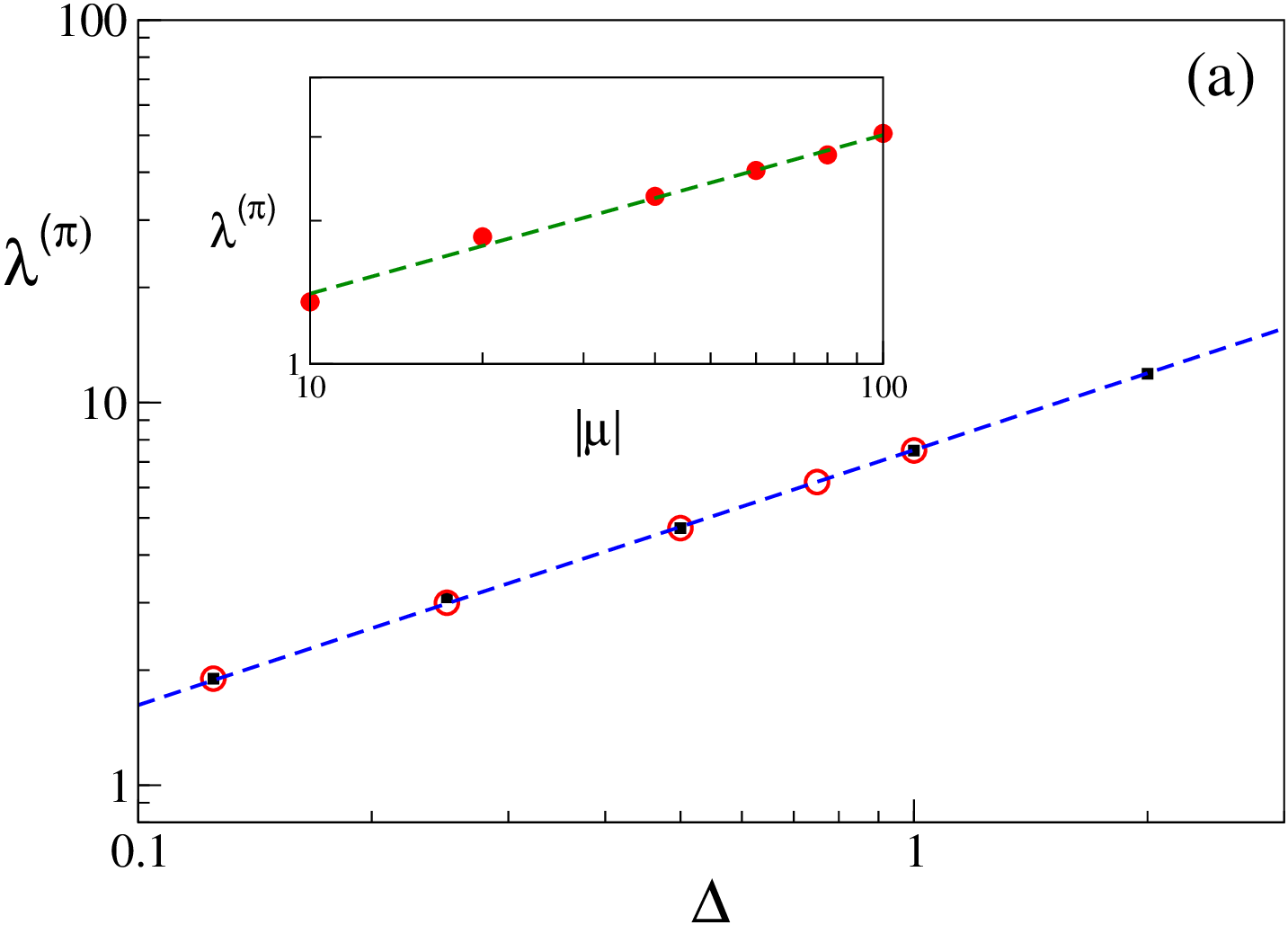}
    \includegraphics[width=0.47\linewidth]{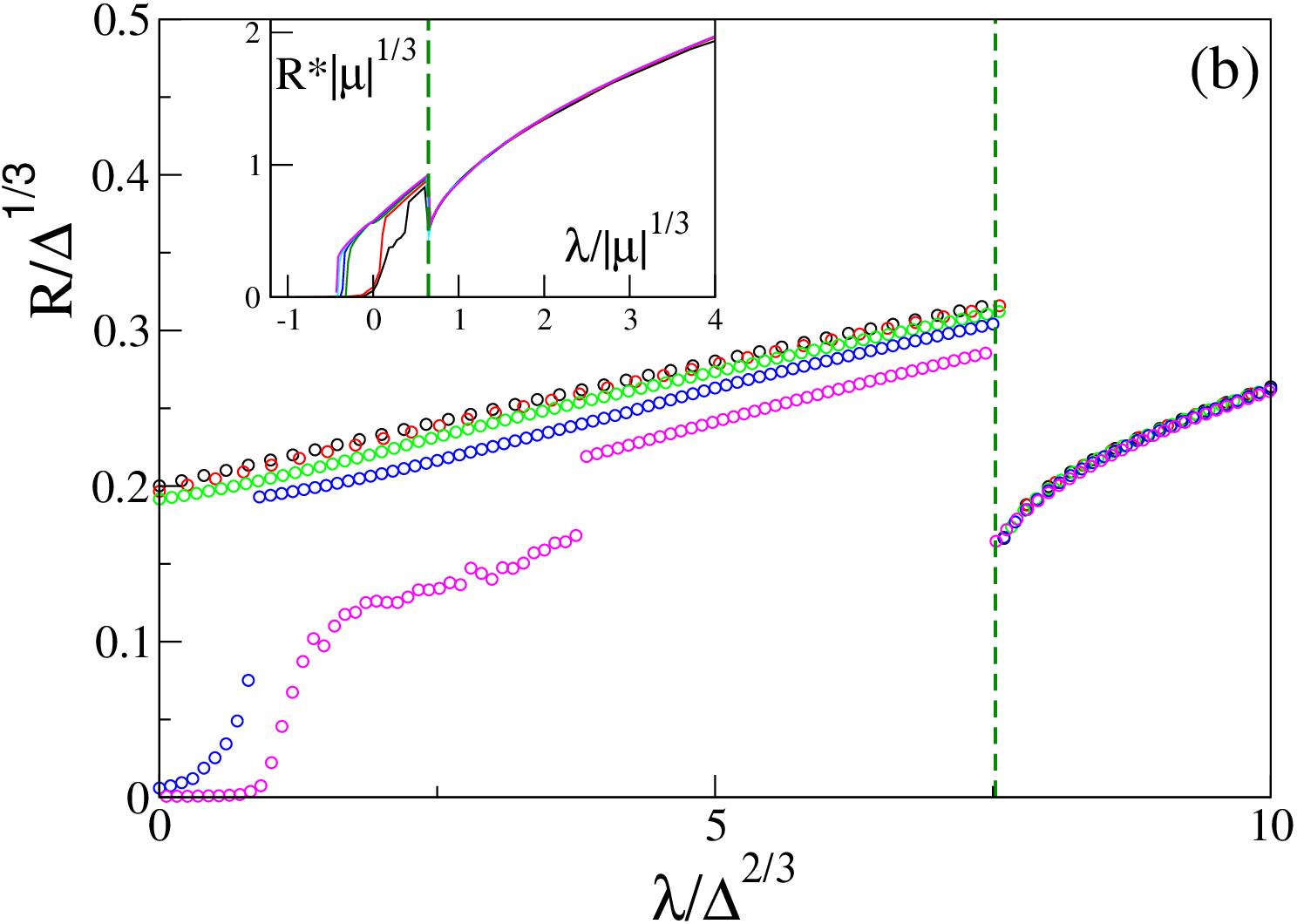}
    \caption{(a) Power-law scaling of  $\lambda^{(\pi)}$ with $\Delta$: numerical simulations (black squares) and data obtained from the self-consistent approach (red circles). The blue dashed line refers to a power-law fitting of the data giving
    $\lambda^{(\pi)} \simeq 7.522 \Delta^{2/3}$. The inset reports the power-law scaling of $\lambda^{(\pi)}$ with $|\mu|$:
    the red circles are issued from numerical data, while the green dashed line refers to a power-law fitting of the data giving
    $\lambda^{(\pi)} \simeq 0.6522 |\mu|^{1/3}$. (b) Rescaled order parameters $R/\Delta^{1/3}$ as a function of the rescaled pair-wise interaction strength $\lambda/\Delta^{2/3}$. Different colored circles correspond to adiabatic simulations performed by following the BA protocol for different $\Delta$ values: black ($\Delta=0.125$), red ($\Delta=0.25$), green ($\Delta=0.50$),
    blue ($\Delta=1.0$) and magenta ($\Delta=2.0$). The vertical dashed green line refers to the rescaled critical value 
    $\lambda^{(\pi)}/\Delta^{2/3}= 7.522$. In the inset are reported the rescaled order parameters  $R|\mu|^{1/3}$
    versus the rescaled pair-wise interaction strength $\lambda/|\mu|^{1/3}$.
    Different colors refer to simulations performed following the BA protocol for different $\mu$ values:
    black ($\mu=-10$), red ($\mu=-20$), green ($\mu=-40$), blue ($\mu=-60$), cyan ($\mu=-80$) and magenta ($\mu=-100$).
    The vertical dashed green line denotes the rescaled critical parameter value ${\lambda}^{(\pi)}/|\mu|^{1/3} = 0.6522$. 
    Parameters, when not differently specified, $N = 100000$, $\mu = -100$, $\Delta=0.25$,
    $\Delta \lambda = 0.025 - 0.10$, $dt = 0.01$, $T_t=500$  $T_a = 200$.}
    \label{fig:PI_Scaling}
\end{figure*}

In the following we examine the results found with the BA protocol and, specifically, the scaling  laws applicable to $\lambda^{(\pi)}$
and to $R$ for $\lambda \ge \lambda^{(\pi)}$. In the Appendix \ref{appA} we have derived a theoretical estimation of the critical pair-wise
coupling $\lambda^{(\pi)}$ under the hypothesis that the destabilization of the bi-cluster state
occurs whenever a sufficient number of oscillators escape from the potential wells. To be more specific,
by considering the oscillators locked in the well located at $+{\tilde \phi}$,
we find the value of the pair-wise coupling for which a sufficient portion of oscillators with $\omega \ge {\bar \omega}$ 
has positive natural frequencies larger than the maximal possible locked frequency $\Omega(\beta)$.
This calculus gives an estimation of $\lambda^{(\pi)}$ that reads as
\begin{equation}
\lambda^{(\pi)} = \left[ \frac{\sqrt{17} -3}{2} \right] a^{2/3} |\mu|^{1/3} \Delta^{2/3} \quad;
\label{lambda_pi}
\end{equation}
where we have assumed that ${\bar \omega} = a \Delta$. The data reported in Fig. \ref{fig:PI_Scaling} (a)
and in the inset confirm that the scalings of $\lambda^{(\pi)}$ with $\Delta$ and $|\mu|$ appearing
in Eq. \eqref{lambda_pi} are correct.

Furthermore, by performing a numerical fitting on the data, we can derive the value
of $a$. The power-law fitting obtained by varying $\Delta$ 
with fixed $\mu=-100$, is $\lambda^{(\pi)} = 7.522 \Delta^{2/3}$, which gives $a \simeq 3.674$, while the one obtained at $\Delta=0.25$
by varying $\mu$, is $\lambda^{(\pi)} = 0.6522 |\mu|^{1/3}$, from which we obtain $a \simeq 3.751$.
This clearly shows that our expression \eqref{lambda_pi}  for $\lambda^{(\pi)}$ is
fully consistent with the results of the two completely different scaling procedures, 
since the $a$ value differs at most of 2-3 \% in the
two cases. The probability to have a natural frequency larger then ${\bar \omega}= a\Delta$,
for Gaussian distributed frequencies with $a \simeq 3.70$, is of the order of $2.2 \times 10^{-4}$,
thus meaning that a few oscillators (one or two) escaping from the well are sufficient to induce the $\pi$-transition,
even for a network of size $N=100000$, which is the number of oscillators employed for the numerical fittings.

Finally, the scaling laws for the order parameter $R$, reported in Fig. \ref{fig:PI_Scaling} (b) and in the inset for $\lambda \ge \lambda^{(\pi)}$, can be simply obtained by employing the expression $R^{(*)}=\sqrt{\lambda/|\mu|}$ and by rescaling
$\lambda$ with $\Delta$ and $\mu$ by following the expression in Eq. \eqref{lambda_pi}, i.e
\begin{equation}
{\tilde R} = R \left(\frac{|\mu|}{\Delta} \right)^{1/3}= \sqrt{{\tilde \lambda}}    \quad {\rm with}   \quad {\tilde \lambda} = \frac{\lambda}{|\mu|^{1/3} \Delta^{2/3}} \enskip .
\label{scalR}
\end{equation}
As discussed in Appendix \ref{appA}, the approximation $R^{(*)}$ is well verified
for the FA protocol, while in the present case, corresponding to the configuration
$\eta = +1$ and BA protocol, it is reasonably good at large $\lambda$ only, well beyond the
$\pi$-transition. Despite this, assuming that the order parameter scales as $R^{(*)}$ allows us
to derive the scaling laws \eqref{lambda_pi} and \eqref{scalR} that are consistent
with the numerical data.

\subsubsection{Effect of Noise}
\label{noise}

To test the robustness of the observed transitions 
it is fundamental to examine the effect of noise on the reported results.
In order to examine this aspect, we considered additive uncorrelated Gaussian noise with 
zero mean and standard deviation $\gamma$.

\begin{figure*}
    \centering
    \includegraphics[width=0.47\linewidth]{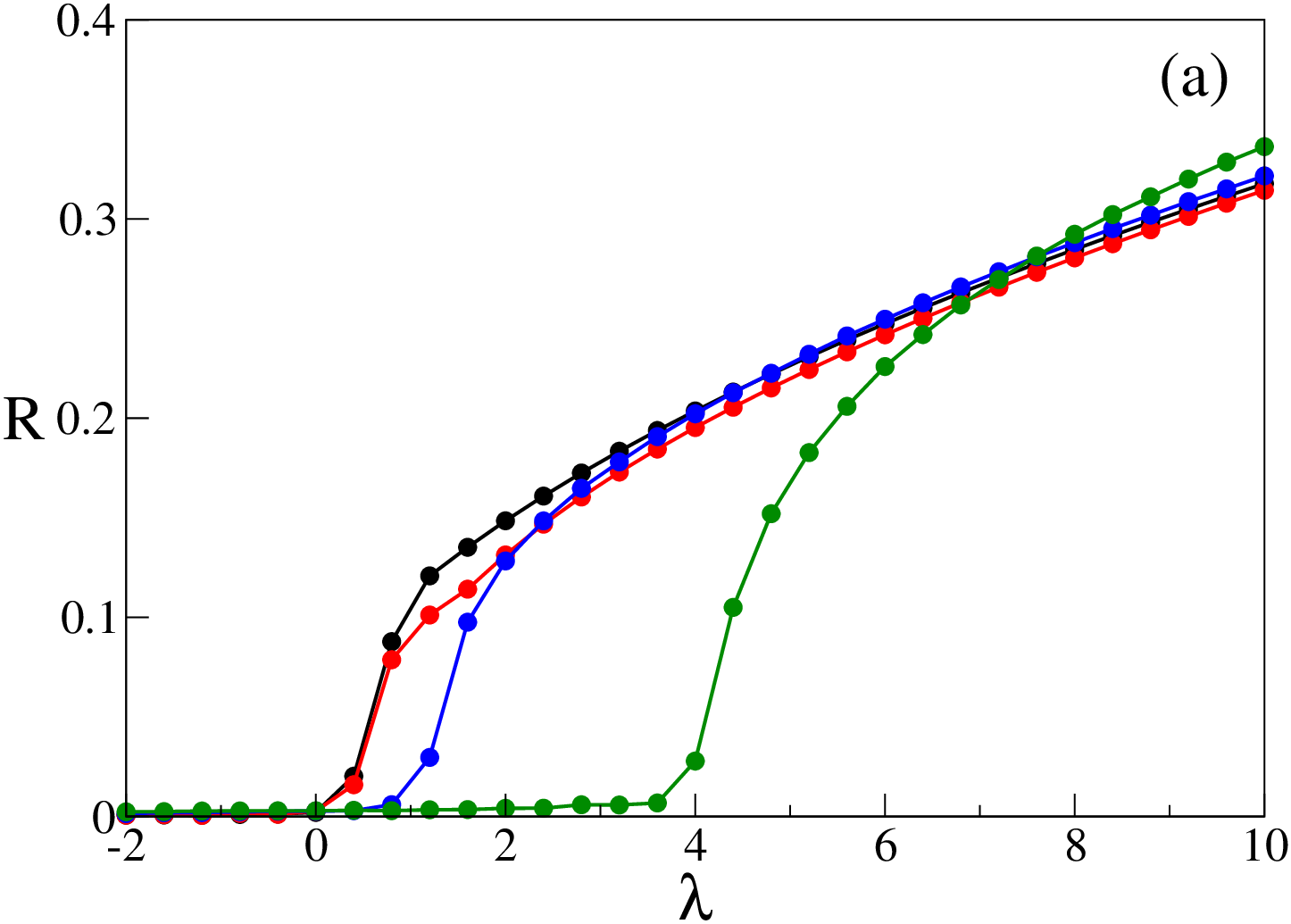}
    \includegraphics[width=0.49\linewidth]{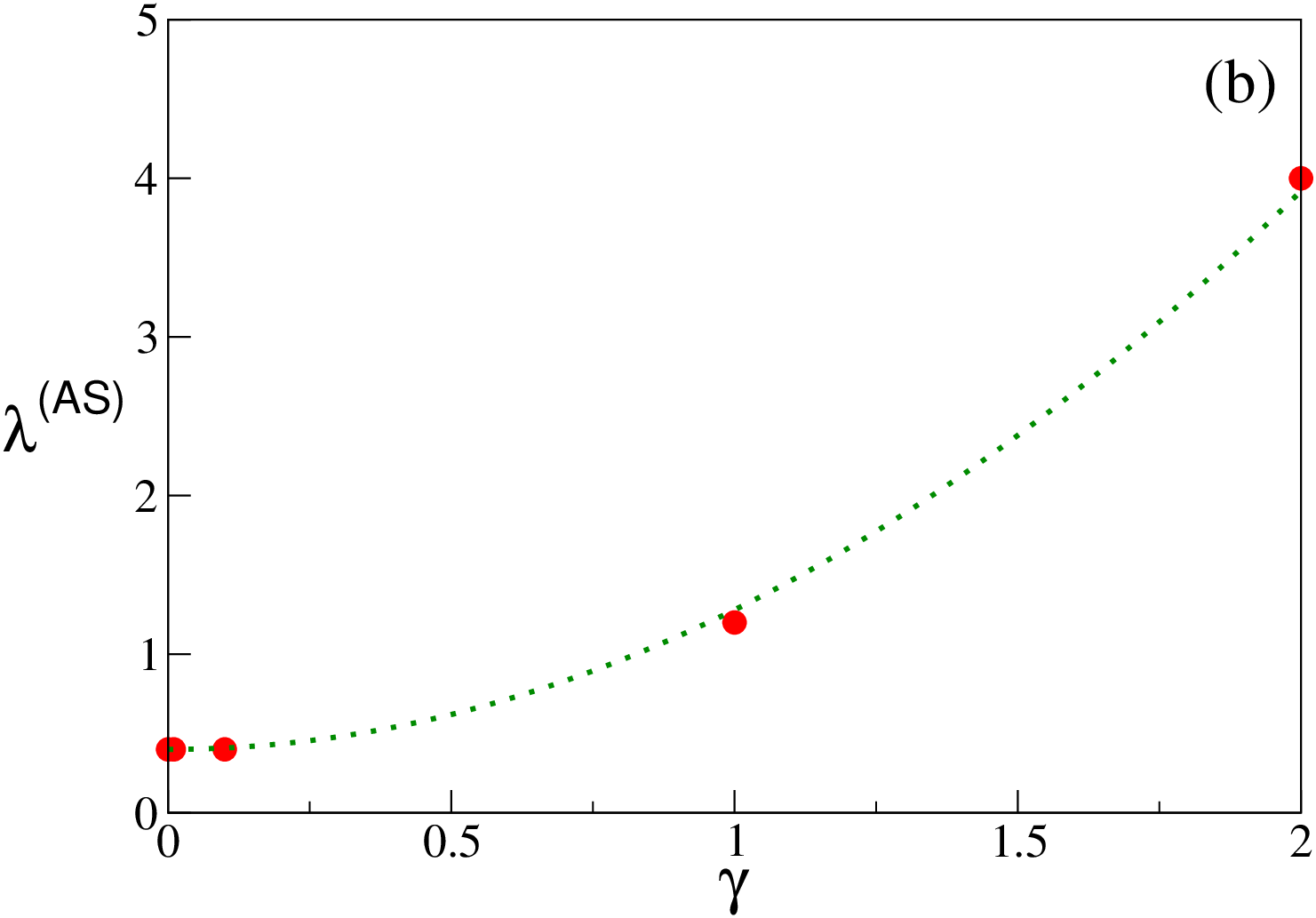}
    \caption{(a) Order parameter $R$, obtained by employing the FA prototol, versus $\lambda$, for different level of noise:
    the lines and symbols refer to $\gamma=0$ (black), $\gamma=0.1$ (red), $\gamma=1$ (red)
    and $\gamma=2$ (green).  (b)  Value of the critical pair-wise coupling $\lambda^{(AS)}$ versus the noise amplitude $\gamma$. The green dotted line refers to the result obtained by fitting the data (red circles) with a parabolic profile: namely, 
    $\lambda^{(AS)} = \lambda^{(AS)}(\gamma=0) + 0.88 \gamma^2$.    
Other parameters: $N = 100000$, $\mu = -100$, $\Delta=0.25$, $\Delta\lambda = 0.10$, $dt = 0.01$, $T_t=500$  $T_a = 200$.}
    \label{fig:FWD_Noise}
\end{figure*}

Firstly, we consider how the simulations performed by following the FA protocol are modified by noise.
The result of this analysis is reported in Fig. \ref{fig:FWD_Noise}, where it is evident that the noise
stabilizes the asynchronous regime, which looses stability at larger values with respect to the noiseless case. In particular, one
observes a quadratic growth of the critical pair-wise coupling associated to the synchronization transition, as
\begin{equation}
\lambda^{(AS)}(\gamma) = \lambda^{AS}(\gamma=0) + 0.88 \gamma^2 \enskip .
\label{lASnoise}
\end{equation}
This result refers to the parameters considered in Fig. \ref{fig:FWD_Noise} (b) and
to the fitting of the data there displayed.
A growth of the critical coupling with the variance of the noise has been reported for the
usual Kuramoto model \cite{Acebron2005}, indeed this result should be expected since the triadic interaction is irrelevant
for this analysis.

For sufficiently large noise amplitude $\gamma$ and pairwise-coupling strenght $\lambda$, it turns out that
the noise has a counter-intuitive effect. Indeed, as shown in Fig. \ref{fig:FWD_Noise} (a), the value of the order parameter R
is larger for $\gamma=2$ than for smaller $\gamma$-values, as soon as $\lambda \ge 6$.
This is due to the fact that the noise reduces the high level of
synchronization of the oscillators within each cluster observable at zero noise.
As already mentioned, usually $R^{(c)} \ge 0.98$ for $\lambda \ge 0.55$.

The high value of $R^{(c)}$ leads us to a quite good approximation,
where the network of oscillators can be substituted
by two oscillators of mass $N/2$, at a distance $\Delta \Phi$, with an order parameter
given by $R^{(a)}$ \eqref{Ra}. The value of $R^{(a)}$ is usually much smaller than $R^{(c)}$
in each cluster and this represents a strong cancellation effect due to the fact that the phase clusters are almost in
phase opposition. Therefore, if the noise promotes the desynchronization of the oscillators within each cluster
or even their escape from the clusters, this induces a reduction of
the cancellation effect, since these oscillators are no more blocked in
{\it almost} phase opposition.

\begin{figure*}
    \centering
    \includegraphics[width=0.47\linewidth]{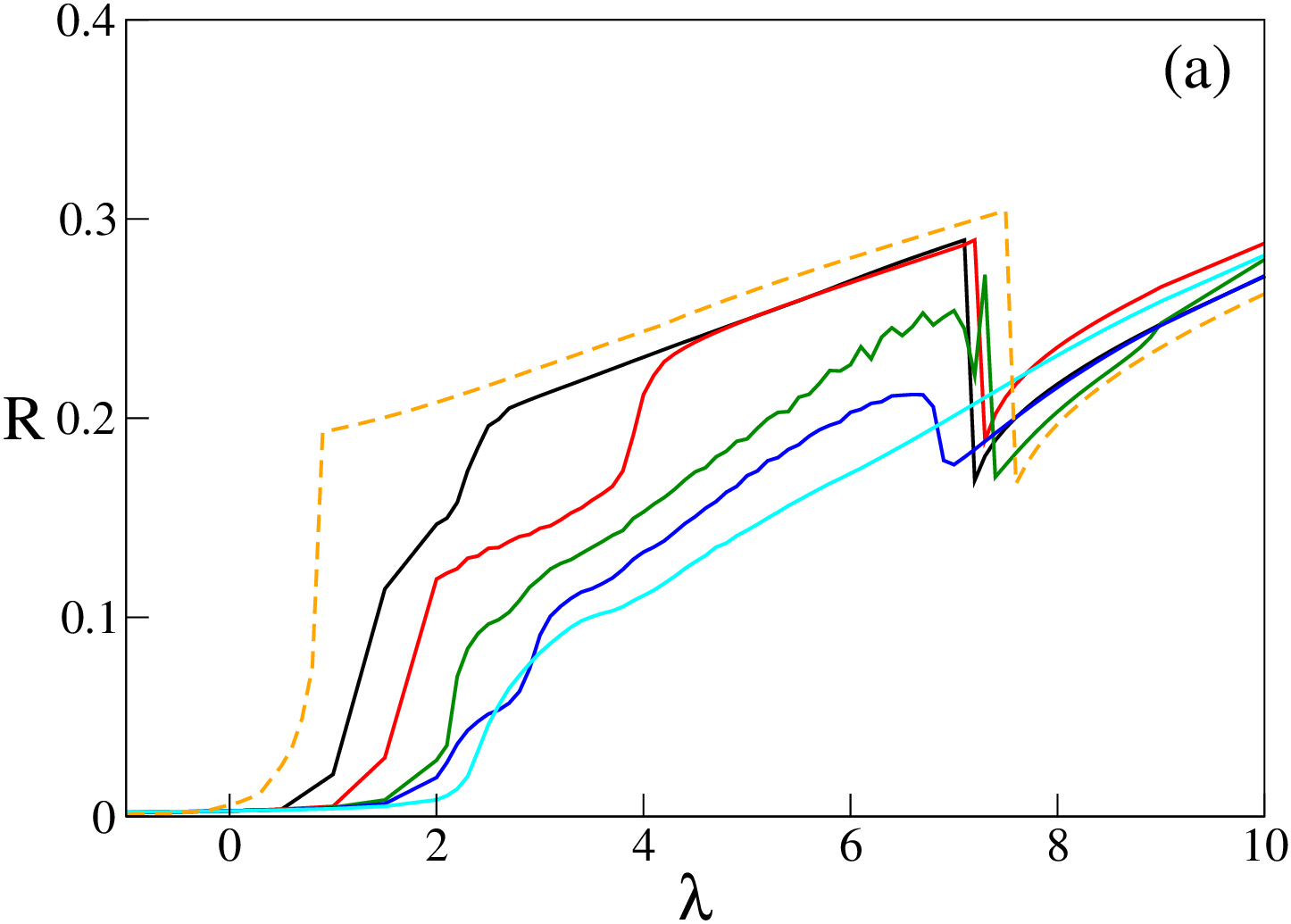}
    \includegraphics[width=0.49\linewidth]{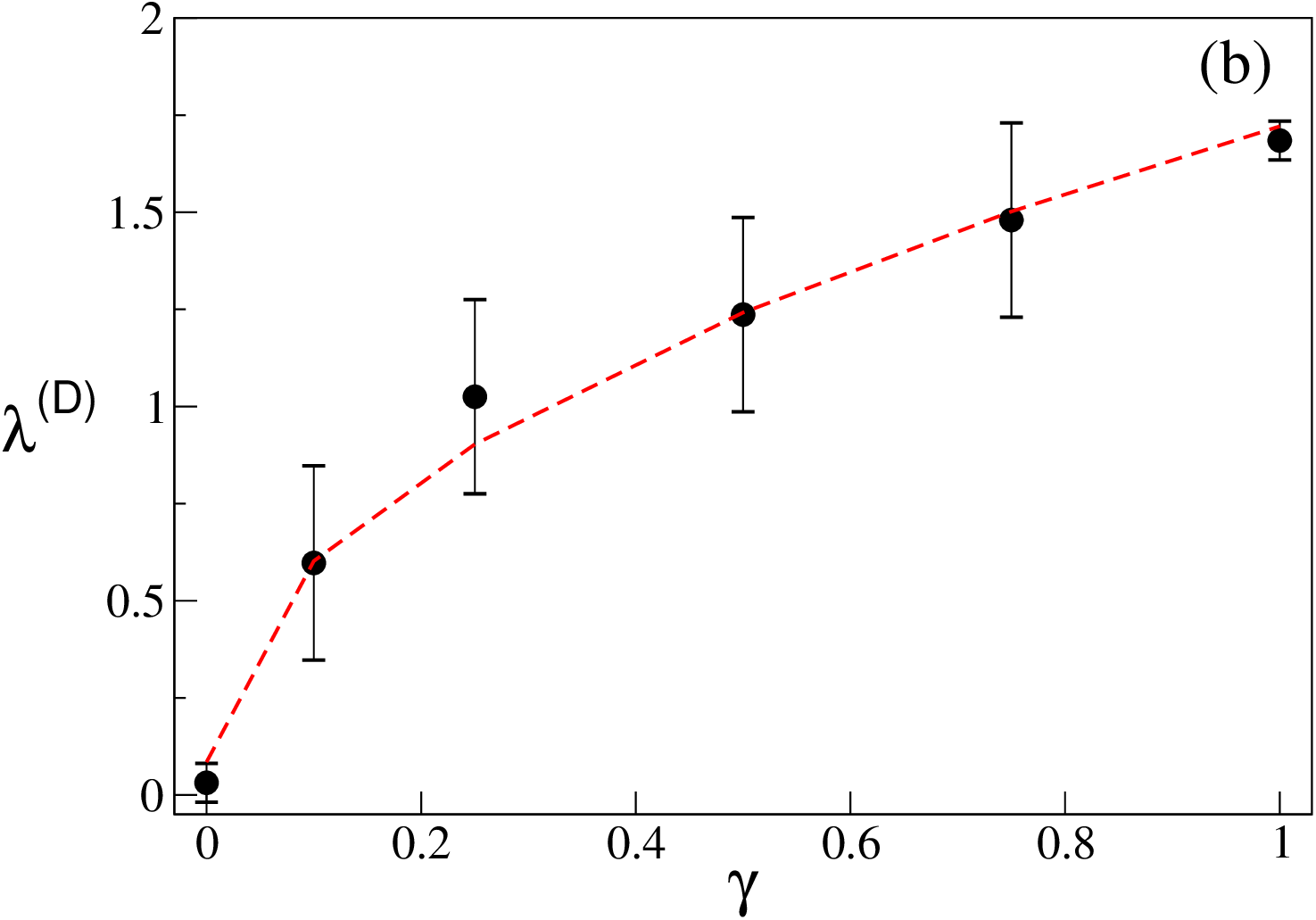}
    \caption{(a) Order parameter $R$, obtained by employing the BA protocol, versus $\lambda$, for different level of noise: namely, $\gamma=0$ (orange dashed line), $\gamma=0.1$ (black solid line), $\gamma=0.25$ (red solid line), $\gamma=0.50$ (green solid line), $\gamma=0.75$ (blue solid line) and
$\gamma=1$ (cyan solid line).  (b)  Value of the critical pair-wise coupling $\lambda^{(D)}$ versus the noise amplitude $\gamma$. The red dashed line refers to a fitting to the data (black circles) 
$\lambda^{(D)} = 0.0847 +1.6365\sqrt{\gamma}$. The order parameters have been averaged
over 10 different noise realizations.     
Other parameters: $N = 100000$, $\mu = -100$, $\Delta=1.00$,
$\Delta\lambda = 0.10 - 0.50$, $dt = 0.01$, $T_t=500$  $T_a = 200$.}
    \label{fig:BWD_Noise}
\end{figure*}

The next aspect to investigate is the role played by the noise in shaping the signature of the $\pi$-transition
and the possibility that the noise makes the jump disappear in the order parameter curve obtained following the BA protocol.
As shown in Fig. \ref{fig:BWD_Noise} (a), the noiseless $\pi$-transition for $\Delta =1$ occurs
at $\lambda^{(\pi)} \simeq 7.55$, while the presence of noise shifts the transition point to a smaller
value. For $\gamma=0.1-0.75$ we observe $\lambda^{(\pi)} \simeq 6.9-7.4$, but without a clear
tendency to increase or decrease with $\gamma$. However, the $\pi$-transition disappears only
for $\gamma \ge \Delta$, i.e. only when the amplitude of the noise becomes compararable with
the width of the distribution of the quenched disorder $\Delta$. This result assesses the robustness
of the $\pi$-transition for finite, but moderate amplitudes of the noise.

As a latter aspect we have examined the influence of noise 
on the desyncronization transition occuring when the system returns to the asynchronous
state. As shown in Fig. \ref{fig:BWD_Noise} (b), $\lambda^{(D)}$ grows with the
noise amplitude, since the system desynchronizes at larger pair-wise coupling by decreasing $\lambda$. The fitting of the data
gives a growth described by a power-law with an exponent $1/2$
\begin{equation}
\lambda^{(D)}(\gamma) = 0.0847 +1.6365\sqrt{\gamma} \quad .
\label{lDnoise}
\end{equation}
Hoxwever, we have no theoretical argument to explain this dependence.

\subsubsection{The generalized $\pi$-transition}
\label{generalizations}

\begin{figure*}
\centering
 \includegraphics[width=0.49\linewidth]{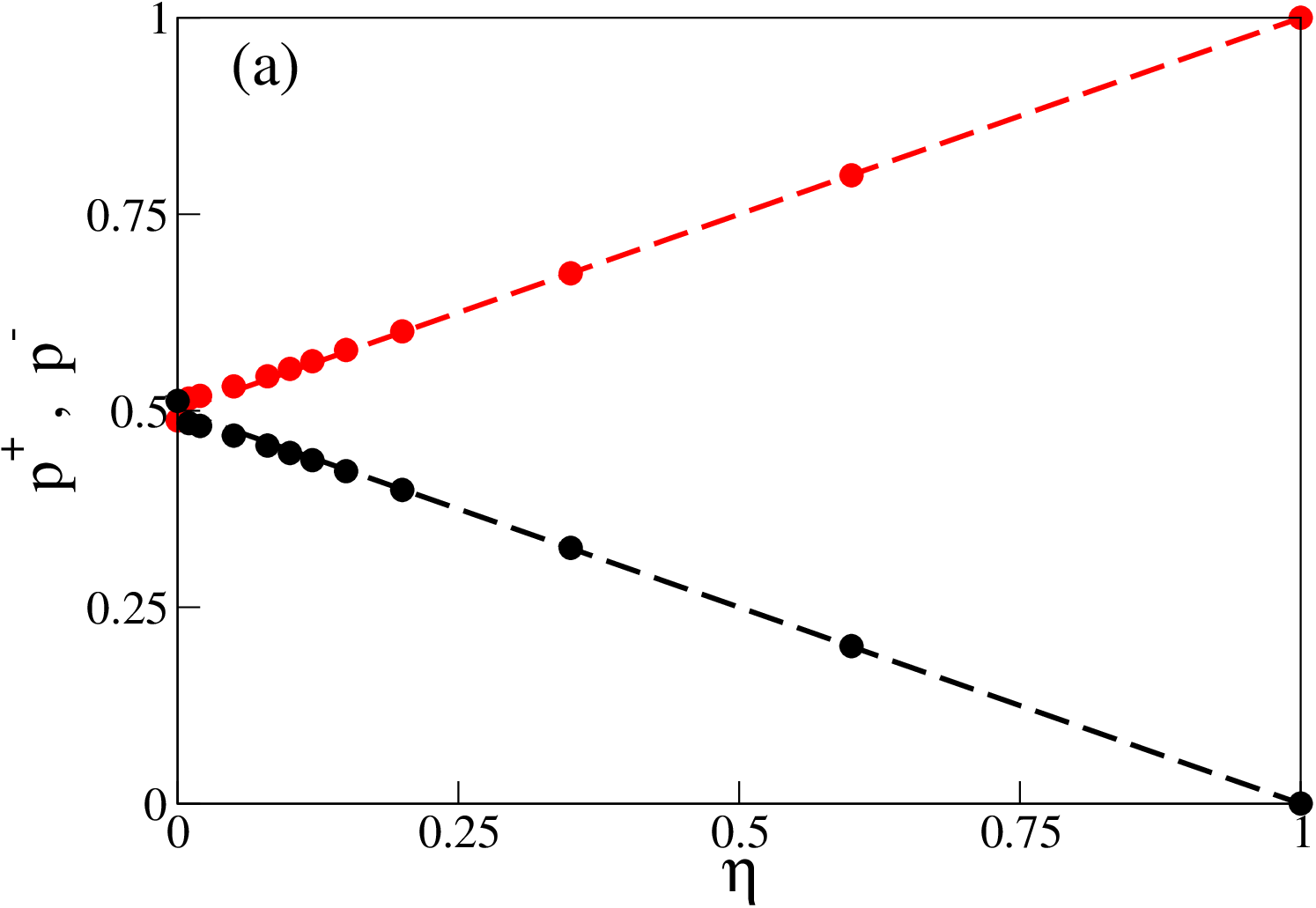}
 \includegraphics[width=0.47\linewidth]{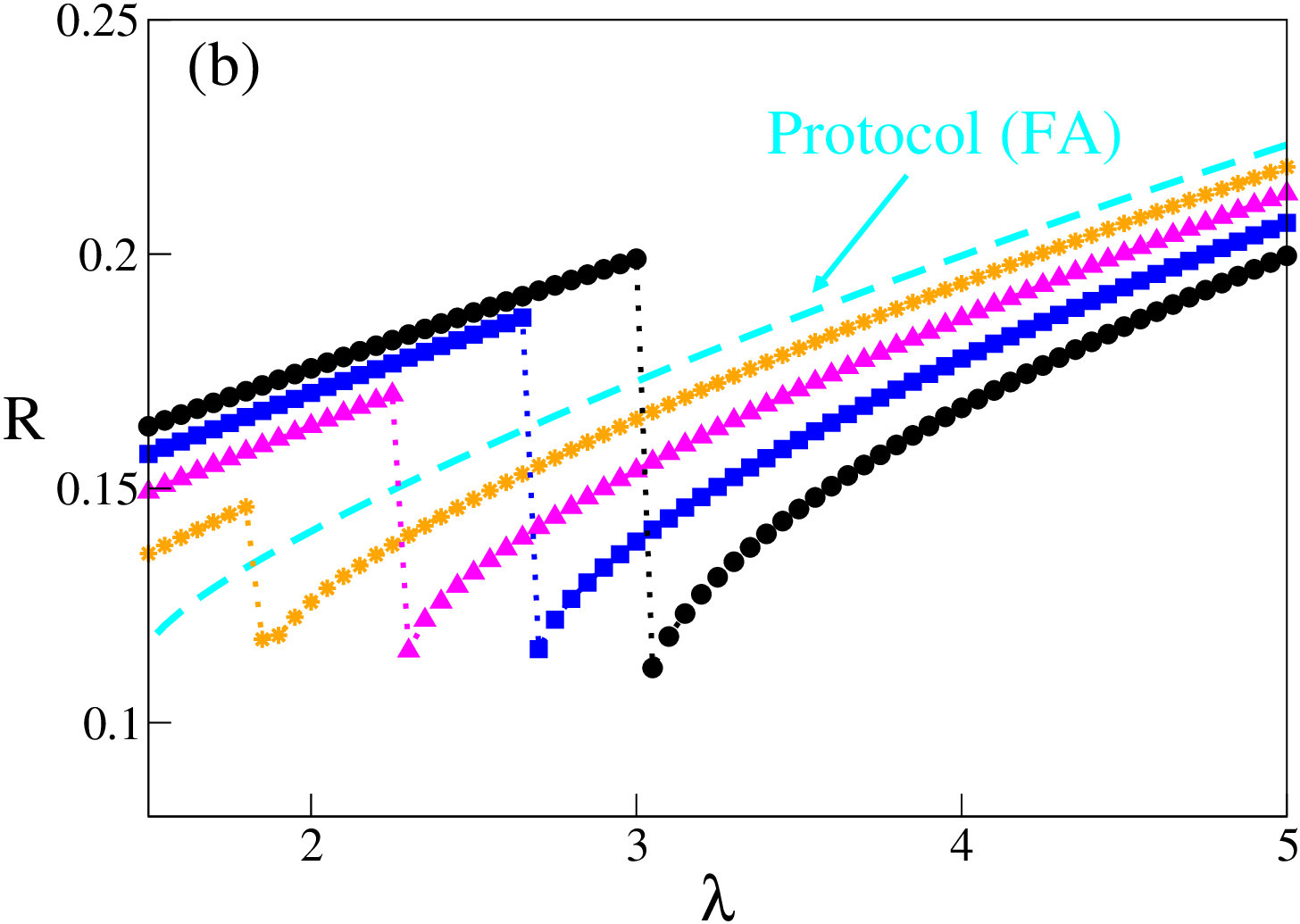}
	\caption{(a) Percentage of oscillators with positive $p^+$ (red circles) and negative $p^-$ (black circles) natural frequencies contained in the positive well versus the level of initial
	synchronization $\eta \ge 0$. The dashed red (black) line refers to the analytic
	expression $p^+=(1+\eta)/2$ ($p^-=(1-\eta)/2$). (b) $R$ versus $\lambda$ obtained for a
	different percentage $\eta \ge 0$ of initially clusterized oscillators by following the BA protocol: namely, $\eta=+1$ (black circles), $\eta=+0.75$ (blue squares), $\eta=+0.50$ (magenta triangles) and $\eta=+0.25$ (orange stars). The cyan dashed line refers to the FA protocol, specifically to the synchronization transition curve obtained starting from  asynchronous initial conditions and corresponding to $\eta=0$.The simulations have been performed with the same parameter values employed in Fig. \ref{fig:uni_neg}.
	}
    \label{fig:pi_eta}
\end{figure*}

The same analysis reported in the sub-section \ref{desynch} for BA protocol, is repeated here by varying the different
percentage $\eta \ge 0$ of initially phase-locked oscillators. 
As already mentioned in the sub-section \ref{simprot}, by initializing, at some large $\lambda$, a percentage $\eta$ of oscillators with the same phase $\theta_0$ and a percentage $1-\eta$  with random phases in the interval $[-\pi,+\pi]$, the final configuration, termed $+\eta$, will be a two cluster state with a percentage $p^+=(1+\eta)/2$ ($p^-=(1-\eta)/2$) of oscillators with positive (negative)
$\omega_i$ in the positive phase well, while the oscillators located in the well
at negative phases will be in the symmetric configuration. Indeed this has
been numerically verified, as shown in Fig. \ref{fig:pi_eta} (a), for
$N=100000$ oscillators at $\lambda=10$. It should be stressed that the number
of oscillators in each well is always almost $N/2$ to a very high level of approximation.

The focus of this sub-section is to examine how the $\pi$-transition is modified by the different
fraction $\eta \ge 0$ of initially synchronized oscillators. The simulations are performed by following the BA protocol,
where initially a percentage $\eta$ of the oscillators' phases are set to the same value,
while the phases of the remaining oscillators are randomly selected. The corresponding results are shown in Fig. \ref{fig:pi_eta} (a). Independently of the chosen $\eta > 0$ value,  the order parameter $R$ decreases smoothly with the control parameter $\lambda$ and then, at a certain value $\lambda^{(\pi)}(\eta)$, it presents an abrupt jump to a higher value. All the discontinuous transitions at $\lambda^{(\pi)}(\eta)$ are associated to the fact that the two clusters reach an anti-phase configuration, as we have verified. In particular, the configuration $+\eta$ becomes unstable at the corresponding
$\pi$-transition giving rise to the symmetric configuration $-\eta$.

For decreasing $\eta$ the amplitude of the jump at  $\lambda^{(\pi)}(\eta)$ decreases,
while the value of the transition point shifts to lower values.
One observes that, in the limit $\eta\to 0$, the solution obtained
with the FA protocol is recovered. Specifically, this corresponds to
a configuration where each well contains 50\% of oscillators with positive
and negative $\omega_i$. In such a case the $\pi$-transition disappears 
and the curve $R$ becomes continuous. A linear fitting 
of the data $\lambda^{(\pi)}(\eta)$ vs $\eta$ is reasonably good and allows us to extrapolate
the value where the $\pi$-transition asymptotically disappears, i.e. $\lambda^{(\pi)}(\eta=0) \simeq 1.45$.
This value is not far from $\lambda_S^{(0)} \simeq 1.39$,
where the two cluster solution disappears due to a saddle-node bifurcation in the self consistent approach.

\begin{figure*}
\centering
 \includegraphics[width=0.49\linewidth]{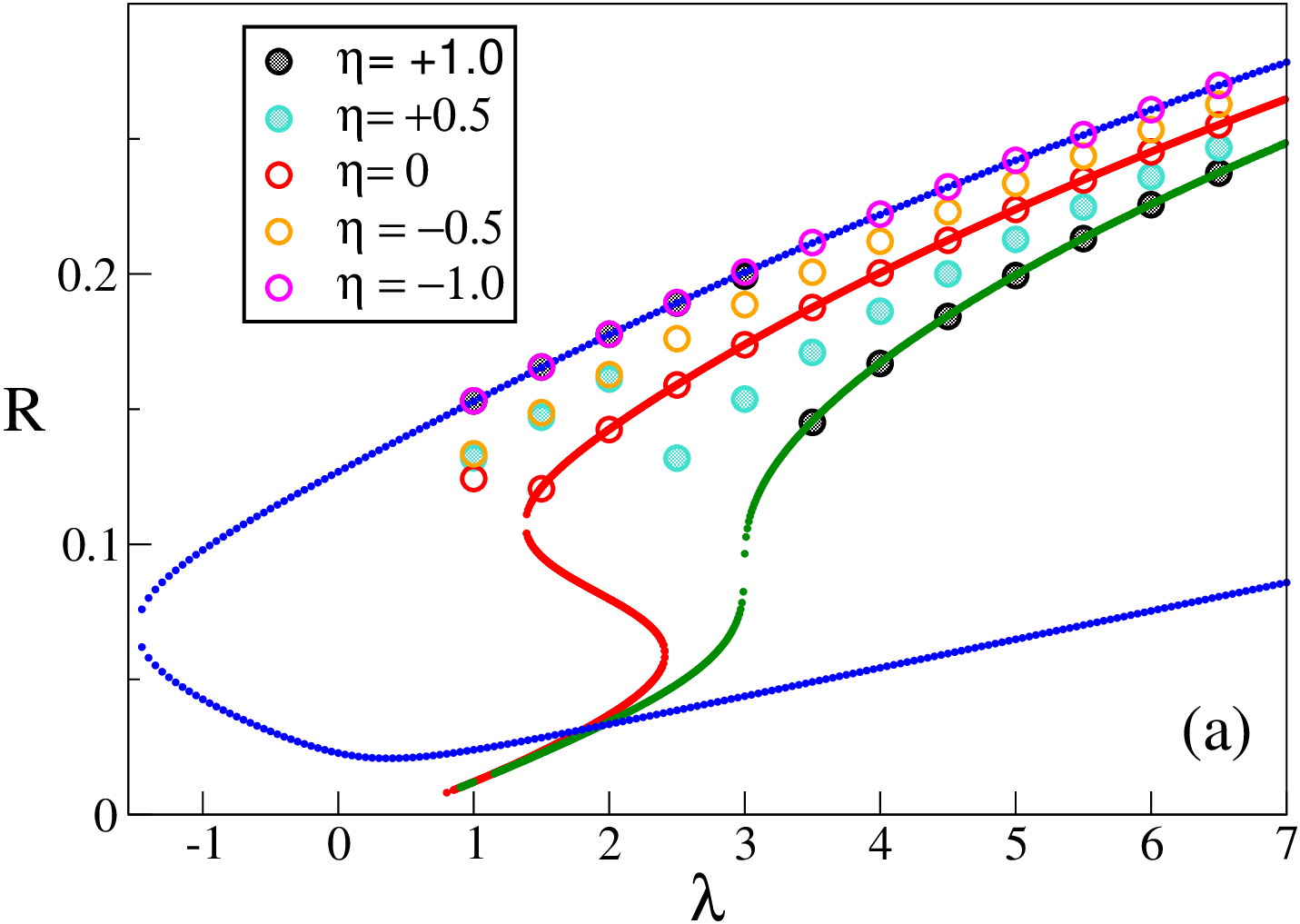}
 \includegraphics[width=0.49\linewidth]{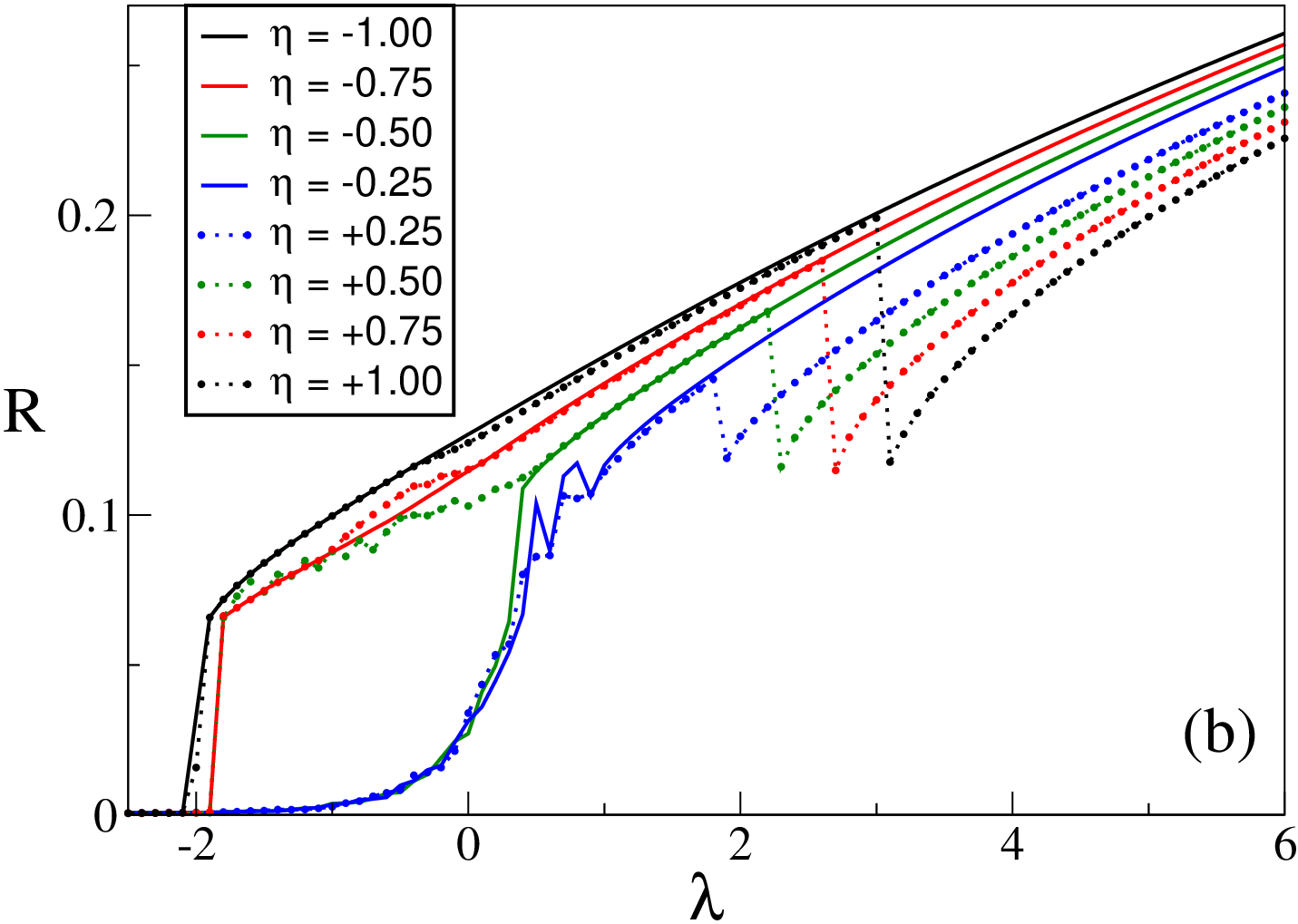}
\caption{(a) $R$ versus $\lambda$ for different initial configurations parametrized
	by the value of $\eta$. The significance of the different colored circles is explained in the legend. The self consistent solutions corresponding to $R[+1]$ (green dotted line),
	 $R[0]$ (red dotted line) and $R[-1]$ (blue dotted line) are also reported.
	 (b) $R$ versus $\lambda$ obtained with the BA protocol by considering different initial configurations parametrized by the value of $\eta$
	 (the specific values are reported in the legend).
  The simulations have been performed by considering random distributed Gaussian frequencies with $\Delta=0.25$,
  by employing a 4th order Runge-Kutta scheme with $dt=0.01$ and the remaining
  parameter values as in Fig. \ref{fig:uni_neg}.
	}
    \label{fig:pi_eta2}
\end{figure*}

The same results can be obtained by starting with different percentages $\eta \ge 0$ of
initially clusterized oscillators, without employing a quasi-adiabatic protocol (data not shown).
To better clarify this aspect let us consider non adiabatic simulations with 
different $\lambda \in [+1:+6.5]$. In particular, we have repeated the simulations described above by starting with five different initial configurations parametrized by  $\eta = +1, +0.5, 0, -0.5$ and -1 (for a precise definition see sub-section \ref{simprot}).
The results are shown in Fig. \ref{fig:pi_eta2} (b).
Let us consider the configuration $\eta=+1$: the simulations
(opaque black circles) coincide perfectly with the self-consistent result $R[+1]$ 
(green dotted lines) for $\lambda > \lambda^{(\pi)}$ while, for lower $\lambda$-values, the
circles jump to the self-consistent solution $R[-1]$ (blue dotted line) as expected,
and essentially coincide with the data obtained for the initial configuration
$\eta=-1$ (empty magenta circles). A similar behaviour is observable for the configuration $\eta=+0.5$ : 
for $\lambda > \lambda^{(\pi)}(\eta=+0.5)$ the value of $R$ (opaque turquoise circles) decreases
smoothly with $\lambda$ and, at the corresponding $\pi$-transition, the $R$ value jumps to the
values obtained for the configuration $\lambda=-0.5$ (orange empty circles).

As a final aspect, let us investigate the results obtained with the BA protocol
whenever the oscillators are initially clusterized in two clusters corresponding to the configurations
denoted as $\eta = -1, -0.75, -0.5, -0.25, +0.25, +0.50, +0.75$ and +1.  As shown in Fig. \ref{fig:pi_eta2} (b),
for decreasing values of  $1 \ge \eta > 0$
we observe, as already mentioned, that the $\pi$-transition shifts at lower $\lambda$ values
and that the system jumps from the configuration $+\eta$ to $-\eta$ at the transition point.
On the other hand, simulations corresponding to configurations with $\eta < 0$
do not display the discontinuous $\pi$-transition. In this case, the value of $R$ decreases smoothly with $\lambda$ until the two cluster configuration disappears at some critical value  $\lambda_S^{(\eta)}$, while at $\lambda^{(D)}(\eta)$ the system becomes completely asynchronous.

From the results reported before, i.e. that $lim_{\eta \to 0} \lambda^{(\pi)}(\eta) \simeq \lambda_S^{(0)}$,
it is evident that $\lambda^{(\pi)}(\eta)$ should be rather termed as $\lambda_S^{(\eta)}$ for consistency.
However, since the $\pi$-transition was previously reported elsewhere \cite{carballosa2023},
we have preferred to maintain here such nomenclature for the saddle-node bifurcations observed at $\eta >0$ \cite{note1}.

\section{The $\pi$-transition in adaptive Kuramoto models}

In this section we will show that the $\pi$-transition can be observed also
in other variants of the Kuramoto model presenting adaptation. In particular, it can be observed in
Kuramoto models where the coupling strengths are plastic, i.e. evolve in time,
and in the Kuramoto model with inertia, where each oscillator can adapt istantaneously
its phase velocity with respect to its natural frequency \cite{ermentrout1991}.
 
\subsection{Adaptive Kuramoto model}

Recently an adaptive Kuramoto model has been proposed in the so-called
row average approximation \cite{cestnik2025}, where the coupling strenghts
$\{k_i\}$ are adaptive and depends on the considered phase oscillator only.
The model can be rewritten in the following formulation
\begin{eqnarray}
 \frac{d\theta_i(t)}{dt} &=& \omega_i+\frac{k_i}{N}\sum^N_j\sin{(\theta_j-\theta_i)}
\label{eq:adapt1} \\
 \tau_A \frac{d k_i(t)}{dt} &=& \left(\lambda + \frac{\mu}{N}\sum^N_k\cos{(\theta_k-\theta_i)} - k_i \right)
    \label{eq:adapt2}
\end{eqnarray}
where $i=1,\dots, N$ and $\tau_A$ represents the adaptation time scale.
It can be easily shown that in the limit of fast adaptation $\tau_A << 1$,
this model becomes identical to the Kuramoto model with higher-order interactions studied in this paper, namely Eq. \eqref{eq:2}.
Specifically, in the fast adaptation limit, the coupling strenghts evolve much faster than the
phases, therefore they can be approssimated with the instantaneous
values $k_i=\lambda + \frac{\mu}{N}\sum^N_k\cos{(\theta_k-\theta_i)}$.
By substituting this expression in the equation \eqref{eq:adapt1} for the evolution of the phases,
it is straightforward to show that the two models coincide.

To reinforce this parallelism one can notice that, for the locked oscillators, characterized by
$\dot \theta_i =  \dot k_i=0$, the relationship between the locked frequencies and their
phases is exactly given by the expression \eqref{locked} found for our model \cite{cestnik2025}.
This result opens an interesting research avenue devoted to the study of the 
possible connections existing between adaptive and higher-order models.

\begin{figure*}
\centering
 \includegraphics[width=0.49\linewidth]{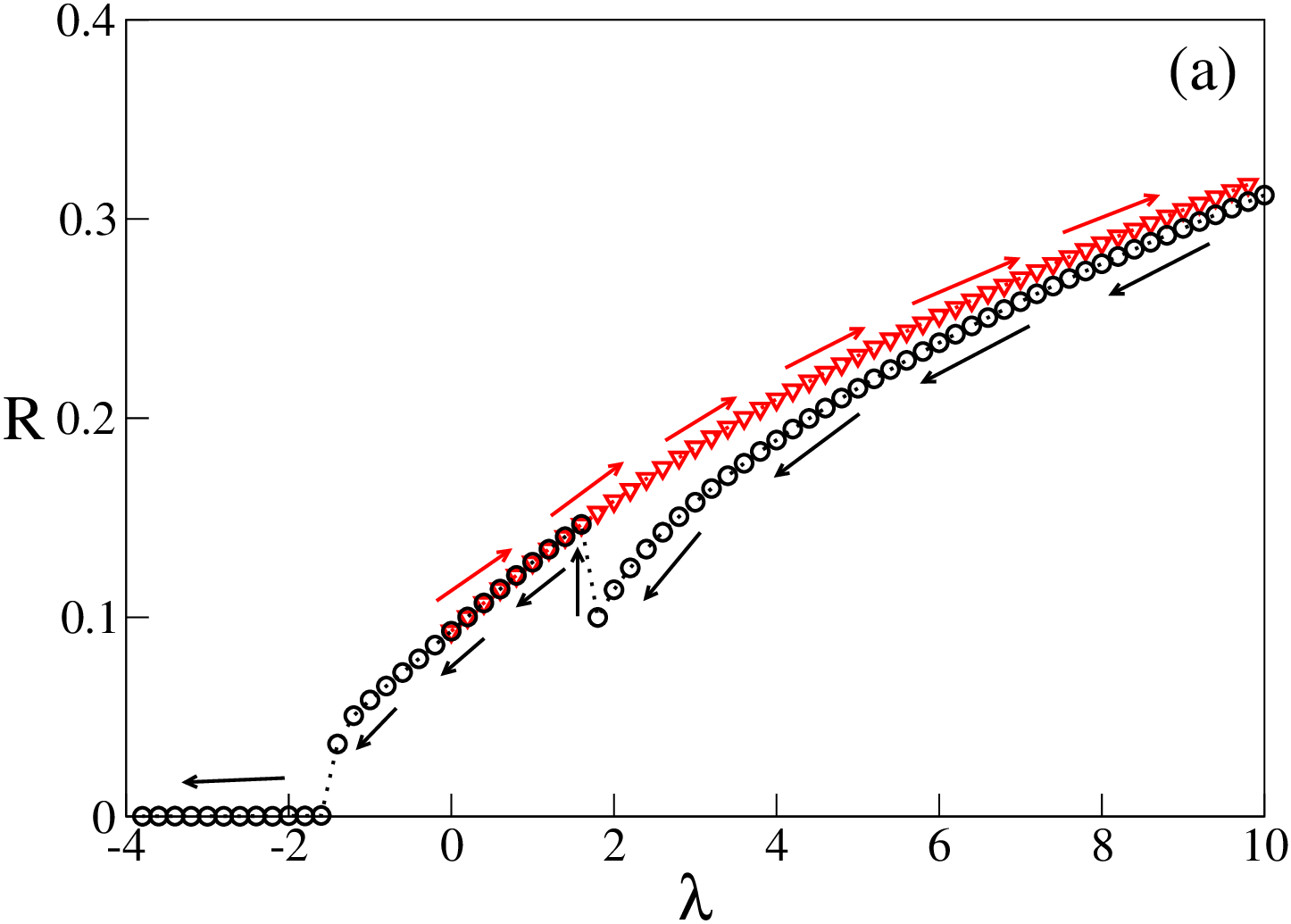}
 \includegraphics[width=0.49\linewidth]{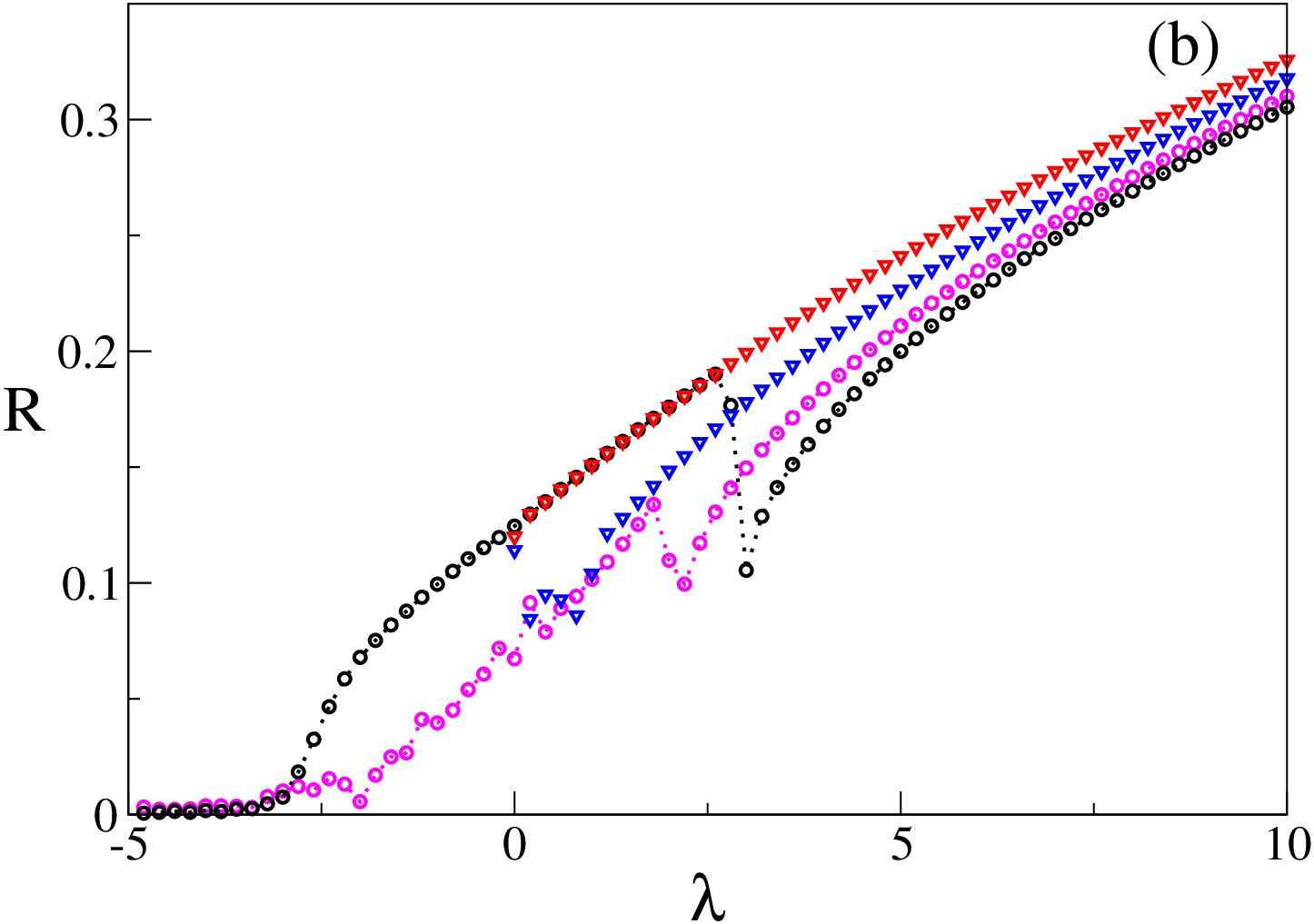}
\caption{$R$ versus $\lambda$ for the adaptive Kuramoto model \eqref{eq:adapt1} \eqref{eq:adapt2}  (a) 
and the Kuramoto model with inertia \eqref{eq:iner1} \eqref{eq:iner2} obtained by following
the BA protocol (circles) and, subsequently, the FA protocol (triangles) starting from $\lambda=0$, using as
initial state the final state obtained by the previous BA simulation. In (a) the data refers to $\Delta=0.1$ and $\tau_A=0.1$,
while in (b) $\Delta=0.25$ and $M=0.1$ (magenta circles and blue triangles) and $M=1$ (black circles and red triangles).
The simulations have been performed by considering deterministically distributed Gaussian frequencies with standard deviation $\Delta$,
by employing a 4th order Runge-Kutta scheme with $dt=0.01$, for a network of size $N=10000$ and $\mu=-100$.
	}
    \label{fig:adapt}
\end{figure*}

Regarding the $\pi$-transition, we have performed simulations following the BA protocol,
with a small $\tau_A=0.1$ and with deterministically distributed Gaussian natural frequencies with $\Delta=0.1$.
The signature of the $\pi$-transition, that is present also in this case, is shown in Fig. \ref{fig:adapt} (a),
where the behavior of the order parameter $R$ as a function of the coupling constant $\lambda$ (black circles) displays a clear jump
to a higher value at $\lambda^{\pi)}=1.70(1)$, which corresponds to the analytical solution \eqref{lambda_pi} with $a=5.2673$.
The results correspond to the configuration $\eta=+1$.
To verify that also in this context we can interpret the $\pi$-transition as a tipping point for the
model, we considered the final state of the model at $\lambda=0$ as the initial condition to
restart the simulations following the FA protocol for increasing $\lambda$. The corresponding results are
reported as red triangles in Fig. \ref{fig:adapt} (a) and clearly show that the system
now follows a different path corresponding to the configuration $\eta=-1$, as in our original model.
 
We noticed that, by reducing $\tau_A$ to a smaller value, namely $\tau_A=0.01$,
we obtain exactly the same results, thus indicating that $\tau_A$ is irrelevant if sufficiently small.
 
\subsection{Kuramoto model with inertia}

In order to stress the adaptation mechanism, the Kuramoto model with inertia, in
presence of pair-wise and triadic interactions, can be written as follows 
\begin{eqnarray}
\frac{d\theta_i(t)}{dt} &=& \omega_i+\psi_i  \quad i=1,\dots, N 
\label{eq:iner1} \\
M \frac{d \psi_i(t)}{dt} &=& -\psi_i + \frac{\lambda}{N}\sum^N_j\sin{(\theta_j-\theta_i)}  \nonumber \\
  &+& \frac{\mu}{2N^2}\sum^N_{j,k =1}\sin{(\theta_j+\theta_k-2\theta_i)}    
   \enskip ; 
    \label{eq:iner2}
\end{eqnarray}
where $\psi_i$ is the instantaneous deviation of the
phase velocity $\dot \theta_i$ from the natural frequency $\omega_i$ \cite{berner2021}, while the mass $M$ plays the role of an adaptation time-scale in the present context.

We have performed the same experiment done in the previous sub-section for the model
\eqref{eq:iner1}-\eqref{eq:iner2} for $M=0.1$ and $M=1$ with deterministic
Gaussian distributed natural frequencies with $\Delta=0.25$. In both cases
we have a $\pi$-transition characterized by a jump from a configuration $\eta=+1$ to
a configuration $\eta=-1$, where the system remains if the pair-wise coupling is increased back
to values larger than $\lambda^{(\pi)}$. At variance with the adaptive case,
here the time-scale, controlled by the value of the mass, seems to have a role as it is testified by the fact that, for $M=0.1$
we have found $\lambda^{(\pi)} \simeq 3.0$, i.e. essentially the same value found
without inertia, while at $M=1$ the transition is shifted to a smaller
$\lambda$ value.

\section{Summary and Outlook}

In this paper we have analyzed a Kuramoto model presenting the usual
pair-wise coupling plus a repulsive triadic interaction that 
contrasts the pair-wise attraction. The typical partially synchronized
configuration observable for this model is a two cluster state
induced by the symmetric triadic interaction that gives rise to
a bi-harmonic term in the single oscillator phase with a quadratic amplitude
in the modulus of the Kuramoto order parameter $R$ \cite{Battiston2020}.
At the mean-field level the dynamics of this Kuramoto model can be interpreted
as that of a damped particle in a potential $V_r$, that can display
one or two potential wells. In the case of a single potential well, we 
observe the usual partial synchronization phenomenon present in the standard
Kuramoto model, while the two cluster state emerges when the potential $V_r$ display two symmetric minima.

The two clusters are symmetric and contain an equal number ($N/2$) of oscillators, apart finite size fluctuations. Despite this, an asymmetry can be induced
by populating the two clusters in an unbalanced manner, where the percentages $p^+$ and $p^-$ 
of oscillators with positive and negative natural frequencies $\omega_i$ is not equal to 50\% in each 
cluster. Indeed, due to this unbalance, even for fixed pair-wise ($\lambda$) and triadic ($\mu$) interaction strengths,
one can observe a continuum of stable clusterized states characterized by different values of $R$.
A continuum of cluster states has been also identified in previous works, concerning Kuramoto oscillators with an attractive bi-harmonic coupling \cite{komarov2014} or with attractive higher-order interactions \cite{ashwin2016,carballosa2023},
 but in such a case the states were characterized by a different number of oscillators populating each cluster,
since the two clusters were not symmetric, and not by an unbalance in their composition as here.

We have identified all these different two cluster states in terms of a single parameter $\eta$, ranging from -1 to +1 and measuring the
unbalance within each cluster. The configuration with $\eta=0$ corresponds to the balanced case, where the two clusters are equally populated with
oscillators with positive and negative $\omega_i$. This two cluster state emerges from the
asynchronous regime by increasing the pair-wise coupling $\lambda$ (for fixed
$\mu$) in a two step process. First, the asynchronous state looses stability at $\lambda^{(AS)}$ via a super-critical Hopf bifurcation,
as in the usual Kuramoto model, since the triadic term (proportional to $R^2$) is irrelevant for the stability analysis
\cite{strogatz1991}. At larger $\lambda$
the already partially synchronized oscillators give rise to the two cluster state denoted as $\eta=0$
via a saddle-node bifurcation at $\lambda_S^{(0)}$; this further transition is joined to a small jump in the value of $R$.
This kind of transition has been termed {\it tiered synchronization} in Kuramoto models
with asymmetric higher order interactions, where it is observable only in presence an extra ingredient, like delay \cite{skardal2022}
or adaptativity \cite{rajwani2023}.

By further increasing the pair-wise coupling at sufficiently large values (namely $\lambda > |\mu|$), the two clusters
merge in an unique fully synchronized cluster. If the pair-wise coupling is now decreased in a quasi-adiabatic manner,
one observes the emergence of a different two cluster state, thus clearly indicating that the transition is
hysteretic. The new two cluster state, denoted as $\eta=+1$, corresponds
to all the oscillators with positive (negative) natural frequencies clusterized
in the well associated to positive (negative) phases. The configuration $\eta=+1$ emerges 
spontaneously from the fully synchronized phase by decreasing $\lambda$ since it is the most energetically
favourable. However, also the symmetric configuration, denoted
by $\eta=-1$, coexists with this configuration, but it cannot be directly reached from the fully synchronized
phase due to energetic barriers. Indeed, the configuration $\eta=+1$ exists (stable) only for $\lambda$ larger
than a critical value $\lambda^{(\pi)}$, corresponding to the so-called $\pi$-transition.

Below $\lambda^{(\pi)}$ the state $\eta=+1$ destabilizes since the pair-wise coupling $\lambda$ results too weak
to maintain the angle between the two clusters constant and smaller than $\pi$. In particular, at the transition,
the two clusters reach exactly an anti-phase position, this leads $R$ to vanish and consequently also
the mean-field potential $V_r$, that is proportional to $R$, to vanish. However, since the oscillators
in each cluster are highly synchronized, they tend to remain clusterized even after the catastophe occurs
and the system reorganize in the symmetric configuration $\eta=-1$, which exists stable also for $\lambda < \lambda^{(\pi)}$,
corresponding to an angle between the two clusters smaller than $\pi$, and therefore to a higher value of $R$.
It should be remarked that the configuration $\eta=-1$ is also the unique configuration, among those
still existing below the $\pi$-transition,  where all the oscillators with positive
and negative $\omega_i$ are confined in a single well. 
 
We have derived an analytical expression for $\lambda^{(\pi)}$ (see Appendix \ref{appA})
as well as a scaling law for $R$ (above the $\pi$-transition), as a function of $\mu$ and the width $\Delta$ of the Gaussian natural frequency
distribution by assuming that the two cluster state becomes unstable when a certain percentage
of oscillators with larger natural frequencies unlock. The found scaling laws are well reproduced
by the numerical data.

As a further aspect we have analyzed the influence of the noise on the found transitions.
The most relevant result is that the $\pi$-transition is robust to external fluctuations as far as
the amplitude of the noise is smaller than $\Delta$, i.e. the standard deviation of the
quenched disorder. In the future we plan to extend the investigation on the robustness of
this transition by considering other higher order terms (like asymmetric triadic or interactions involving four oscillators).

The $\pi$-transition can be generally observed whenever, at sufficiently large $\lambda$, one considers
a portion $\eta > 0$ of initially synchronized oscillators. This initial state spontaneously gives rise to a two cluster state with
a percentage  $(p^+=(1+\eta)/2, p^-=(1-\eta)/2)$ of oscillators in a certain potential well and
$(1-p^+,1-p^-)$ in the other one. These configurations are characterized by the unbalance parameter $\eta >0$,
and the symmetric ones by $-\eta$. The cluster state with configuration $\eta >0$, despite being energetically favored
at the moment of the formation, does not survive below a certain pair-wise coupling $\lambda^{(\pi)}(\eta)$. Indeed,
for $\lambda < \lambda^{(\pi)}(\eta)$ the $\eta$ configuration jumps in the symmetric one (denoted as $-\eta$) 
where the population of oscillators in each well are exchanged with respect to the configuration $+\eta$.
The jump observable in the order parameter at the $\pi$-transition decreases with $\eta$ as well
as the value of $\lambda^{(\pi)}(\eta)$. The $\pi$-transition disappears at $\eta=0$, corresponding 
to the balanced configuration. An open question to be investigated in future analysis, is why the less energetically
favored configuration $-\eta$ survives at smaller values of the pair-wise coupling
with respect to the most favored one.

All these $\pi$-transitions can be classified as tipping points \cite{ashwin2012,hastings2026} 
for the system dynamics, since a catastrophic event takes place once the critical coupling $\lambda^{(\pi)}$ is passed.
Specifically, the two clusters in a short time evolve towards an anti-phase configuration, which is catastophic for the present model,
since it  leads to a complete change in the oscillators configuration that jump in a different potential landscape.
Furthermore, once reached the new state, it is not possible to recover
the old one by simply returning to the previous parameter values. It is necessary an extra action to reset
the energy landscape by quenching the oscillators in a single phase cluster. These tipping points
can be classified as B-tipping since they involve a saddle-node bifurcation occurring at the $\pi$-transition
\cite{ashwin2016}. However, they are quite peculiar since they connect
two symmetric states, both characterized by two highly synchronized groups of oscillators,
but associated with different potential profiles. Furthermore, at the $\pi$-transition
the {\it most favourable} state ceases to exist and the system is forced to land in a not energetically favored state in order to survive in its
actual configuration.
 
As a final aspect we have investigated the generality of the observed phenomenon. In particular,
we have shown that an adaptive Kuramoto model recently introduced in \cite{cestnik2025} can be
mapped in our model for sufficiently fast adaptation, where it shows the $\pi$-transition.
Furthermore, the Kuramoto model with inertia \cite{tanaka1997} with triadic repulsive interactions
also exhibits the $\pi$-transition for sufficiently small values of the mass. In both cases
the transitions can be classified as B-tipping points.
Our work, for the first time to our knowledge, reveals that generalizations of the Kuramoto model 
could eventually find application in the context of climate science.  
Moreover,  our results suggest that a connection among models with higher order interactions and
adaptive models should exist and this surely represents a promising direction worth of future investigations.

\acknowledgments
We acknowledge useful exchanges with Christian Bick, Alejandro Carballosa, Rok Cestnik, Holger Kantz, 
Nina La Miciotta, Ananyo Maitra, Erik Andreas Martens, Arkady Pikovsky, Diego Paz\'o, Stefano Ruffo and Serhiy Yanchuk. The interactions mostly occurred during the 860 WE-Heraeus-Seminar "Half a Century of the Kuramoto Model: Explaining Emergent Order in Time and Space" held in 2026 in Bad Honnef (Germany) and co-organised by SO. AT received financial support by CY Generations (Grant No ANR-21-EXES-0008) 
and by CY Initiative (Grant No ANR-16-IDEX-0008), both part of the French programme ``Investissements d'Avenir'' $\#$France2030. The research has been partially supported by the ICSC Project: “Centro Nazionale di Ricerca in HPC, Big Data and Quantum Computing - Spoke 8: Insilico Medicine and Omics Data” (CN 00000013 – Avviso n. 3138 del 16 dicembre 2021).

\appendix

\section{Derivation of the critical coupling $\lambda^{(\pi)}$}
\label{appA}
 
In order to give an estimation of the critical coupling $\lambda^{(\pi)}$ 
at which the clusterized configuration $\eta = + 1$ disappears when decreasing $\lambda$ and
maintainig $\mu$ constant, we evaluate the value of $\lambda$ for which
a sufficient percentage of oscillators, with natural frequencies larger than ${\bar \omega}$,
escapes from the potential wells, thus destabilizing the cluster state.

To perform the calculus we assume that ${\bar \omega}$ is proportional to the width of the Gaussian distribution, i.e.
\begin{equation}
{\bar \omega} = a \Delta
\end{equation}
where the value of $a$ will be discussed in the following,
but it will not influence the scaling laws we derive.

In particular, we estimate when the natural frequency ${\bar \omega}$ becomes
larger then the maximal locked frequency. For $\mu < 0$ this results to be
\begin{equation}
\Omega(\beta)=\lambda R \sin(\beta) + \frac{\mu R^2}{2} \sin(2\beta)
\enskip .
\label{omega_beta}
\end{equation}
 
In order to proceed further it is necessary to estimate the phase (angle) of the locked oscillator with natural frequency ${\bar \omega}$
with respect to the minimum of the well (located at $+{\bar \phi}$):
this angle will be denoted as $+{\bar \phi}+\delta$.
By assuming $\delta <<1$ we can find its approximate value, that reads as
\begin{equation}
\delta = \frac{{\bar \omega}}{|\mu|R^2} \frac{1}{1-u^2},
\label{delta}
\end{equation}
where $u = \lambda/(\mu R)$, as previously stated.

In particular, we wish to estimate whenever ${\bar \phi}+\delta=\beta$, or equivalently,
when $\cos({\bar \phi}+\delta)=\cos(\beta)$. The latter equality
gives rise to the following equation for small $\delta$ angles, to be solved for $\lambda$
\begin{equation}
-u -\sqrt{u^2+8} = 4\left[-u - \frac{{\bar \omega}}{|\mu|R^2} \frac{1}{\sqrt{1-u^2}}\right]
\quad .
\label{eq:1}
\end{equation}

By noticing that $\frac{{\bar \omega}}{|\mu|R^2}\equiv -\frac{{\bar \omega}}{\lambda R} u $ and by setting 
$A= \frac{{\bar \omega}}{\lambda}$ and
$c=\frac{4 A}{R}$, we can rewrite Eq. \eqref{eq:1} as
\begin{equation}
8 -u^4-7u^2 = u^2 \left[9(1-u^2)+c^2 -6c \sqrt{1-u^2}\right]
\enskip .
\label{eq:2a}
\end{equation}

Assuming that $|u| << 1$, we can expand to the first order the square root appearing in the RHS of
Eq. \eqref{eq:2a}. In this way we arrive to a biquadratic equation for $u$
\begin{equation}
8 u^4 -(16 +3c)u^2 + (8+6c -c^2) = 0
\label{eq:3}
\end{equation}
that becomes, by re-expressing $u$ and $c$ in terms of the original variables
\begin{eqnarray}\nonumber
&& 2R^4 -4 R^2\left[A^2 - \left(\frac{\lambda}{\mu}\right)^2\right]
+A R \left[6 R^2 - \left(\frac{\lambda}{\mu}\right)^2\right] \\
&& + 2 \left(\frac{\lambda}{\mu}\right)^4 =0 \enskip .
\label{eq:4}
\end{eqnarray}

We use in the following the approximation $R=\sqrt{\frac{\lambda}{|\mu|}}$, which is only valid at large $\lambda$
when all the oscillators with positive (negative) natural frequencies are clusterized in the well associated to positive (negative) phases.
It is important to notice that, conversely, the above approximation is valid for a wider $\lambda$ range if oscillators with positive
and negative natural frequencies are equally distributed in the two wells.
%Despite this, as we will see in the following,
%this somehow {\it not completely justified} assumption leeds to scaling laws for $\lambda^{(\pi)}$ in good agreement
%with the data.
Substituting the approximation for $R$ in Eq. \eqref{eq:4} we get
\begin{equation}
2 R^6 + 4 R^4 - A R^3 + 2R^2 +  6 A R -4 A^2 =0.
\label{eq:5}
\end{equation}
If now we neglect all the terms $R^p$, with $p \ge 3$, Eq. \eqref{eq:5} becomes a second order equation in $R$
\begin{equation}
R^2 + 3 A R - A^2=0 \enskip .
\label{eq:6}
\end{equation}
Neglecting the higher orders in $R$ is reasonable whenever $R < 1$, as indeed occurs at the $\pi$-transition.
By re-expressing $A= \frac{{\bar \omega}}{\lambda}$ and $R=\sqrt{\lambda/|\mu|}$ we finally get
\begin{equation}
\lambda^3 + 3 {\bar \omega} \sqrt{|\mu|} \lambda^{3/2} -2 {\bar \omega}^2 |\mu| =0
\end{equation}
and by solving for $\lambda^{3/2}$ we have the final expression for the critical pair-wise
coupling at the $\pi$-transition
\begin{equation}
\lambda^{(\pi)} = \left[ \frac{\sqrt{17} -3}{2} \right] a^{2/3} |\mu|^{1/3} \Delta^{2/3}.
\label{lambdapi}
\end{equation}
The obtained scaling law with $|\mu|$ and $\Delta$ is consistent with the ones
reported in Fig. \ref{fig:PI_Scaling} (a) and the corresponding inset.

%\bibliographystyle{apalike}
%\bibliographystyle{apsrev4-1}
%%\bibliographystyle{plain}
%% \bibliographystyle{unsrt}
%\bibliography{biblio}

\begin{thebibliography}{27}
\bibitem [{not()}]{note1}%
  \BibitemOpen
  \href@noop {} {}\bibinfo {note} {By following the present notation of the
  saddle-node bifurcations in terms of the value of the parameter $\eta$
  denoting the configuration, $\lambda^{(\pi)}$ should be indicated as
  $\lambda_S^{(1)}$, but since the $\pi$ transition has been previously
  introduced in \cite{carballosa2023} and it is the main subject of this work
  we prefer to maintain a different notation.}\BibitemShut {Stop}%
\end{thebibliography}


\end{document}